\documentclass{article}

\usepackage{microtype}
\usepackage{graphicx}
\usepackage{subcaption}
\usepackage{booktabs} % for professional tables

\usepackage{hyperref}

\newcommand{\revcolor}{}
\newcommand{\rev}[1]{{\revcolor #1}}
\newif\ifshowresults
\showresultsfalse

\newif\ifshowpending
\showpendingfalse
\newcommand{\pendingbox}[2]{\begin{center}\fcolorbox{gray}{white}{\parbox[c][#1][c]{0.9\linewidth}{\centering\small\textcolor{gray}{#2}}}\end{center}}
\graphicspath{{./}{figures/}}

\usepackage[preprint]{icml2027}

\usepackage{amsmath}
\usepackage{amssymb}
\usepackage{mathtools}
\usepackage{amsthm}

\usepackage[capitalize,noabbrev]{cleveref}

\theoremstyle{plain}

\theoremstyle{definition}

\theoremstyle{remark}

\usepackage[textsize=tiny]{todonotes}

\icmltitlerunning{Astreon: Sensor-Agnostic Self-Supervised Learning for Multi-Band Astronomical Imaging}

\begin{document}

\twocolumn[
  \icmltitle{Astreon: Sensor-Agnostic Self-Supervised Learning for Multi-Band Astronomical Imaging}

  % the [accepted] option to the icml2027 package.


  \icmlsetsymbol{equal}{*}

  \begin{icmlauthorlist}
  \icmlauthor{Arnesh Batra}{equal,iiitd}
  \icmlauthor{Karthik Gaur}{equal,ua}
  \icmlauthor{Paras Balani}{bits}
  \icmlauthor{Ashutosh Ojha}{iitism}
  \icmlauthor{Mywish Anand}{iiith}
  \icmlauthor{Hanna Parul}{lira}
  \icmlauthor{Pranath Reddy}{uah}
  %\icmlauthor{Michael W. Toomey}{mit}
  \icmlauthor{Sergei Gleyzer}{ua}
  \end{icmlauthorlist}

  \icmlaffiliation{iiitd}{Indraprastha Institute of Information Technology Delhi, New Delhi, India}
  \icmlaffiliation{ua}{The University of Alabama, Tuscaloosa, AL, USA}
  \icmlaffiliation{bits}{Birla Institute of Technology \& Science, Pilani, Hyderabad Campus, Hyderabad, Telangana, India}
  \icmlaffiliation{iitism}{Indian Institute of Technology (Indian School of Mines), Dhanbad, Jharkhand, India}
  \icmlaffiliation{iiith}{International Institute of Information Technology, Hyderabad, India}
  \icmlaffiliation{lira}{LIRA, Observatoire de Paris, Universit\'e PSL, Sorbonne Universit\'e, Universit\'e Paris Cit\'e, CY Cergy Paris Universit\'e, CNRS, Meudon, France}
  \icmlaffiliation{uah}{University of Alabama in Huntsville, Huntsville, AL, USA}
  %\icmlaffiliation{mit}{Center for Theoretical Physics, Massachusetts Institute of Technology, Cambridge, MA, USA}

  \icmlcorrespondingauthor{Arnesh Batra}{arnesh23129@iiitd.ac.in}
  \icmlcorrespondingauthor{Karthik Gaur}{kgaur@crimson.ua.edu}

  \icmlkeywords{Self-Supervised Learning, Astronomical Imaging, Multi-Band Imaging, Foundation Models}

  \vskip 0.3in
]



%\printAffiliationsAndNotice{}  % no special notice (required even if empty)
\printAffiliationsAndNotice{\icmlEqualContribution}

\begin{abstract}
Astronomical surveys observe the sky at different wavelengths, spatial resolutions, and depths. These differences complicate the transfer of learned representations across instruments, particularly for models that assume a fixed set of photometric bands. We introduce Astreon, a self-supervised learning framework for multi-band astronomical imaging. Astreon encodes each band independently through a shared tokenizer conditioned on its effective wavelength and combines the resulting representations through cross-band attention. This design accommodates variable filter sets and incomplete band coverage within a single architecture. Using LeJEPA, we independently pretrain two models, Astreon-Rubin and Astreon-Roman, on observations from the Vera C. Rubin Observatory and the Nancy Grace Roman Space Telescope, respectively. \rev{Each has a 15.8-million-parameter encoder, or about 22 million parameters including the pretraining heads.} To the best of our knowledge, Astreon is the first general-purpose astronomical foundation model pretrained on multi-band Roman observations, using approximately 1.5 million sources from commissioning data. We evaluate the frozen representations of both models on galaxy morphology classification, physical property estimation, and structural segmentation using observations from other surveys. On Galaxy10, linear classifiers trained across four filter configurations achieve accuracies of 74.1\% with Astreon-Rubin and 74.6\% with Astreon-Roman when only the $r$ band is available, compared with 61.4\% for AION-1 Base.
\end{abstract}

\section{Introduction}
\label{sec:introduction}

% Motivation for representation learning in astronomical imaging.
% Limitations of existing astronomical foundation models.
% Challenges associated with heterogeneous instruments and filter sets.
% Motivation for pretraining on Rubin and Roman observations.
% Central research questions and summary of contributions.

Astronomical surveys observe overlapping populations of celestial objects with instruments that differ in wavelength coverage, angular resolution, and sensitivity. These differences complicate comparisons across surveys. For example, a difference in the observed fraction of barred galaxies between two surveys may reflect differences in the sampled galaxy populations, in the ability to resolve bars under different observing conditions, or both \citep[e.g.][]{erwin2018, leconte2024}. Observations of the same galaxies across surveys provide a means of studying these effects while holding the population fixed.

Self-supervised learning offers a way to exploit the growing volume of astronomical imaging data without requiring extensive manual annotation \citep{hayat2021ssl,stein2022lenses}. Recent astronomical foundation models have extended this approach to large collections of images, spectra, and catalog measurements, learning representations applicable to a range of scientific tasks \citep{parker2024astroclip,smith2024astropt,parker2025aion}. Their utility across surveys depends in part on how they accommodate differences in the observations available for each source.

A common approach to multi-band imaging is to assign each photometric filter to a fixed input channel. This representation may not transfer to a different instrument, whose filters could vary in number, central wavelength, and transmission profile. Filter coverage can also change within a single survey. In the Roman commissioning data used in this study, eight filters are represented across four pretraining fields, yet no source has observations in all eight filters (\cref{tab:roman}). Restricting the analysis to sources with complete coverage would therefore exclude the entire pretraining sample.

Accommodating variable filter sets addresses only part of the problem. An encoder may accept observations from a second survey while producing representations that require a new classifier to be fitted on that survey. Whether a predictor can be reused without additional labeled observations is particularly relevant when extending an established analysis to a new instrument. A related question arises when multiple surveys observe the same region of the sky. In this setting, observations at complementary wavelengths and spatial resolutions may contain information that is unavailable to either survey alone.

We introduce Astreon, a self-supervised learning framework for multi-band astronomical imaging. Astreon processes each observed band through a shared tokenizer conditioned on its effective wavelength and filter identity. Cross-band attention then combines the available measurements at corresponding spatial positions. This formulation accommodates incomplete filter coverage and permits co-registered observations from multiple instruments to be processed jointly. We train the encoder using LeJEPA \citep{balestriero2025lejepa}, supplemented by an auxiliary objective that predicts photometric and structural properties of the observed source.

We independently pretrain two models on observations from the Vera C. Rubin Observatory and the Nancy Grace Roman Space Telescope. Rubin Data Preview 1 (DP1) provides ground-based optical imaging \citep{rubin_dp1}, while Roman commissioning observations (programs 1049, 1060, 1061,
1084, 1089; \citealt{rdox}) extend from the optical to the
near-infrared at finer angular resolution. 
Using the same architecture and training objective for both datasets allows us to examine how representations learned under different observing conditions transfer to other surveys.

Our contributions are as follows.

\begin{itemize}
    \item We introduce Astreon, a sensor-agnostic architecture for multi-band astronomical imaging that accommodates heterogeneous filter sets and incomplete band coverage.
    \item We independently pretrain two models on Rubin and Roman observations\rev{, each with a 15.8-million-parameter encoder (about 22 million parameters including the pretraining heads)}. To the best of our knowledge, Astreon-Roman is the first general-purpose astronomical foundation model pretrained on multi-band Roman observations, using approximately 1.5 million sources from commissioning data.
    \item We investigate how representations learned from ground-based and space-based observations generalize across surveys and downstream scientific tasks.
    \item We evaluate Astreon's robustness to missing photometric bands and its label and parameter efficiency relative to existing astronomical foundation models.
\end{itemize}

This initial technical report presents the architecture and pretraining of Astreon-Rubin and Astreon-Roman, together with an empirical evaluation of their representations across astronomical surveys and downstream scientific tasks. We reserve controlled comparisons of pretraining objectives and architectural ablations for a subsequent revision.

\begin{figure*}[t]
\centering
\includegraphics[width=\textwidth]{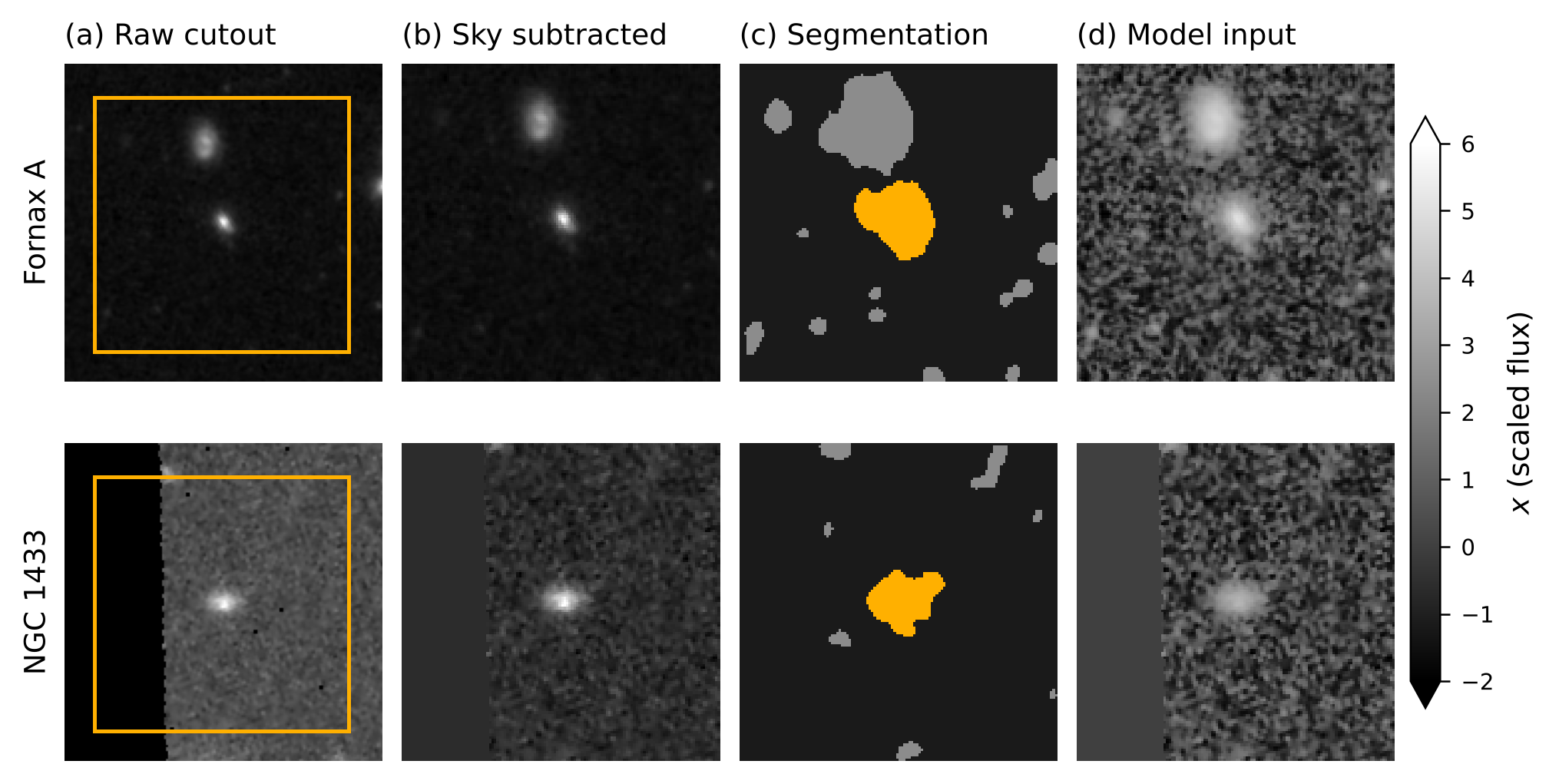}
\caption{\revcolor Preprocessing of two Roman sources, shown in the F158 filter. (a) Raw cutout; the box marks the $128 \times 128$ pixel area that we keep. (b) After subtracting the background. (c) Segmentation map from all available filters, with the target in yellow and other detections in gray. (d) Model input after noise scaling and the arcsinh function. The source in the lower row lies near the edge of the imaged area, and pixels without data are set to zero and masked.}
\label{fig:roman_preprocessing}
\end{figure*}

\section{Related Work}
\label{sec:related_work}

\subsection{Self-Supervised Learning in Astronomy}
\label{sec:ssl_astronomy}

Both contrastive learning \citep{chen2020simclr} and LeJEPA \citep{balestriero2025lejepa} encourage an encoder to produce similar representations of different views of the same source. In astronomy, these representations have been used to classify galaxies by morphology in optical and radio images \citep{hayat2021ssl,lastufka2026radio} and to search for strong gravitational lenses \citep{stein2022lenses}.

The choice of views determines which variations the encoder is encouraged to ignore. In their study of Sloan Digital Sky Survey (SDSS) images, \citet{hayat2021ssl} generated views by adding noise and simulating dust reddening. When the views differ in filter coverage, some quantities may be measurable in only one of them. For example, a direct measurement of a galaxy's $g-r$ color requires both bands. Encouraging agreement between single-band and multi-band views may therefore reduce sensitivity to color even when both bands are available.

\subsection{Astronomical Foundation Models}
\label{sec:astronomical_fms}

The prediction task used during pretraining also shapes the information an encoder retains. Several astronomical foundation models exploit spatial correlations within an image by predicting one region from another. AstroPT predicts successive patches in a spiral sequence \citep{smith2024astropt}, whereas FAMA reconstructs masked patches from the surrounding image \citep{lv2026fama}.

When several measurements of the same source are available, their correspondence provides an additional training signal. AstroCLIP uses paired images and spectra to align their representations through contrastive learning \citep{parker2024astroclip}. AION-1 extends masked prediction across images, spectra, and catalog measurements \citep{parker2025aion}, while FM-JADES-v1 processes catalog measurements alongside image patches from individual filters \citep{ding2026jades}. To encourage Astreon to retain information about color and morphology as band coverage varies, we use photometric and structural measurements as auxiliary prediction targets. The encoder therefore requires no catalog measurements at inference.

\subsection{Multi-Band and Multi-Sensor Representation Learning}
\label{sec:multiband_learning}

A missing observation and a new filter pose different problems for an image encoder. AION-1 assigns nine input channels to the filters of the DESI Legacy Imaging Surveys and Hyper Suprime-Cam and masks those for which observations are unavailable \citep{parker2025aion}. The two $g$ filters occupy separate channels because their spectral responses differ. Accommodating a filter outside the original set may require a change to the input layer. For example, \citet{lv2026fama} modified FAMA's patch embedding layer and fine-tuned the encoder to adapt it from three-channel Legacy Survey images to five-band SDSS images.

An alternative is to represent filter identity independently of channel position. ChannelViT assigns a learned embedding to each channel \citep{bao2024channelvit}, whereas DOFA uses band wavelengths to generate patch embedding weights for Earth observation \citep{xiong2024dofa}. Astreon draws on both approaches by conditioning a shared network on a learned filter embedding and the effective wavelength of each band.

The pixel scale of each instrument also affects how observations from several surveys can be combined. For photometric redshift estimation, \citet{engel2025mantis} found comparable performance whether they stacked images on a common grid or combined features from separate survey encoders. JAISP processes Rubin and Euclid images separately until their feature maps reach a common pixel scale \citep{hemmati2026jaisp}. Astreon operates on registered images and combines features across bands at each sky position.

Paired observations also allow us to vary the survey while holding the galaxy sample fixed. \citet{bulusu2026transfer} used such pairs to study how well a galaxy's embedding in one survey predicts its embedding in another. We test whether a morphology classifier trained on one survey transfers to another by comparing its performance on the same galaxies in both surveys, with the encoder and classifier held fixed.

\section{Pretraining Data}
\label{sec:pretraining_data}

{\revcolor
We pretrain on two datasets that differ in observatory, wavelength range, and angular resolution (\cref{tab:surveys}). Astreon-Rubin uses ground-based optical images and Astreon-Roman uses space-based optical and near-infrared images. The two datasets are never mixed during pretraining. Both are converted to the same $128 \times 128$ pixel stamp format, so the same architecture and objective apply to each.
\par}

\begin{table}[t]
\revcolor
\caption{\revcolor Pretraining datasets. Stamp counts refer to the stamps used for pretraining, after the selections and field holdouts in \cref{sec:dataset_statistics}.}
\label{tab:surveys}
\vskip 0.1in
\centering
\small
\setlength{\tabcolsep}{4pt}
\begin{tabular}{@{}lcc@{}}
\toprule
 & Rubin DP1 & Roman WFI \\
\midrule
Filters & 6 ($ugrizy$) & 8 (F062--F213) \\
Effective wavelength & 0.37--0.97\,$\mu$m & 0.62--2.13\,$\mu$m \\
Pixel scale & $0.2''$ & $0.055''$ \\
Stamp width (128 px) & $25.6''$ & $7.0''$ \\
Fields (train / held out) & 5 / 2 & 4 / 1 \\
Pretraining stamps & 1.646 million & 1.495 million \\
\bottomrule
\end{tabular}
\end{table}

\begin{table*}[t]
\revcolor
\caption{\revcolor Roman pretraining data by field and filter. The pretraining column counts the stamps that pass the S/N selection. The filter columns give the percentage of pretraining stamps with coverage in that filter; the total row covers all pretraining stamps. Depth is the median local $5\sigma$ limit within a $0.4''$ radius over the pretraining stamps that have a measurement. The Abell 3128 row describes its preprocessed stamps; it is held out and enters only the preprocessed total.}
\label{tab:roman}
\vskip 0.1in
\centering
\small
\begin{tabular}{@{}lrrcccccccc@{}}
\toprule
Field & Preprocessed & Pretraining & F062 & F087 & F106 & F129 & F146 & F158 & F184 & F213 \\
\midrule
PFAC deep & 1,066,206 & 827,267 & 0 & 0 & 76.9 & 77.0 & 0 & 97.3 & 77.0 & 0 \\
Fornax A & 889,013 & 479,270 & 100 & 0 & 0 & 0 & 100 & 100 & 0 & 100 \\
NGC 1433 & 155,842 & 110,187 & 93.9 & 93.9 & 93.9 & 93.9 & 0 & 99.9 & 94.0 & 94.0 \\
COSMOS & 92,483 & 78,444 & 100 & 0 & 0 & 0 & 0 & 100 & 0 & 0 \\
Abell 3128 (held out) & 348,118 & 0 & 100 & 0 & 100 & 0 & 99.9 & 100 & 0 & 100 \\
\midrule
Total & 2,551,662 & 1,495,168 & 44.2 & 6.9 & 49.5 & 49.5 & 32.0 & 98.5 & 49.5 & 39.0 \\
Median depth (AB mag) & & & 26.99 & 25.10 & 26.10 & 26.22 & 26.12 & 26.09 & 25.83 & 25.34 \\
\bottomrule
\end{tabular}
\end{table*}

\subsection{Vera C. Rubin Observatory}
\label{sec:rubin_data}

{\revcolor
Rubin Data Preview 1 (DP1) is the first data release of the Vera C. Rubin Observatory \citep{rubin_dp1}. It is based on 1,792 exposures taken over 48 nights in late 2024 with the commissioning camera, LSSTComCam. The release covers about 15\,deg$^2$ in seven separate fields and contains about 2.3 million objects detected in the coadded images. The filters are $u$, $g$, $r$, $i$, $z$, and $y$, although not every field was observed in all six. In the deepest field, the Extended Chandra Deep Field South, the $5\sigma$ point-source depths are 24.55, 26.18, 25.96, 25.71, 25.07, and 23.1 mag, respectively \citep{rubin_dp1}.

We use the \texttt{deep\_coadd} images, which have a pixel scale of $0.2''$, together with the \texttt{Object} catalog. For every catalog object we extract a $128 \times 128$ pixel stamp in each filter with the object at pixel $(64, 64)$. We carry along the variance image and the pixel mask. We apply no cut on brightness or on star--galaxy classification, so the sample contains stars as well as galaxies.
\par}

\subsection{Nancy Grace Roman Space Telescope}
\label{sec:roman_data}

{\revcolor
The Nancy Grace Roman Space Telescope is a 2.4\,m space observatory whose Wide Field Instrument (WFI) images the sky from the optical to the near-infrared \citep{akeson2019wfirst}. We use the MMU Roman WFI dataset\footnote{\url{https://huggingface.co/datasets/MaxRonce/MMU_Roman_WFI}}, a public compilation of commissioning observations that follows the data model of the Multimodal Universe \citep{mmu2024}. It is built from the Level 3 coadds and Level 4 source catalogs of five programs: COSMOS (01049), Fornax A (01060), Abell 3128 (01061), PFAC deep (01084), and NGC 1433 (01089). Because these are commissioning data, focus, calibration, and depth vary between visits.

The dataset contains 2,955,283 candidates. Its authors selected sources that the Roman pipeline classifies as extended, that carry no image quality flags, and that reach a Kron signal-to-noise ratio (S/N) of at least 10 in one visit. Each source has a $160 \times 160$ pixel cutout on a common grid of $0.055''$ per pixel, with inverse variance and a validity mask. The eight filter slots are F062, F087, F106, F129, F146, F158, F184, and F213. No field was observed in all eight, and no source has more than seven (\cref{tab:roman}).

We add two selection steps. First, one source can appear as several catalog entries when its measured position differs between filters or visits. Among entries closer than $0.5''$, we keep the one with the highest aperture S/N. This removes 403,621 entries and leaves 2,551,662. Second, we require an aperture S/N of at least 3 in one or more filters, measured within a $0.4''$ radius, because the catalog S/N is based on a larger aperture and many candidates are barely visible in the cutouts.
\par}

\subsection{Data Preprocessing}
\label{sec:preprocessing}

{\revcolor
\textbf{Normalization.} Depth and background differ between filters and fields, so we normalize each filter of each stamp separately. Let $I$ be the flux image in nJy. We estimate the background $\mu$ as the median of the source-free pixels, and the noise as $\sigma = 1.4826\,\mathrm{median}(|I-\mu|)$ over the same pixels. The model input is
\begin{equation}
    x = \operatorname{arcsinh}\!\left(\frac{I-\mu}{\sigma}\right).
    \label{eq:asinh}
\end{equation}
This function is nearly linear at the noise level and logarithmic for bright pixels. It therefore keeps faint structure visible without saturating bright cores. \cref{fig:roman_preprocessing} shows the steps for two Roman sources.

\textbf{Invalid pixels and missing filters.} Pixels without data are set to zero and recorded in a mask, which also zeroes all flagged pixels when a stamp is loaded for training. A filter is marked as unavailable if at least half of its stamp has no data (for Rubin, also if the central pixel has none), and the model receives this availability mask with the images. Roman stamps with no available filter are excluded from pretraining.

\textbf{Segmentation.} For each stamp we build one segmentation map from all available filters. We sum the background-subtracted, noise-scaled images, divide by the square root of the number of filters, and smooth with a Gaussian of 4 pixels full width at half maximum. We then detect groups of at least 8 connected pixels above $2\sigma$ with SEP \citep{barbary2016sep,bertin1996sextractor}. The segment within 3 pixels of the stamp center is taken as the target.

\textbf{Photometric measurements.} Each stamp is stored with measurements of its flux, colors, light concentration, size, and blending. For Rubin these come from the DP1 \texttt{Object} catalog. The Roman dataset provides only one aperture flux per filter and no point-spread function (PSF). We therefore measure the remaining quantities from the stamps, without PSF correction, and omit S\'ersic and bulge--disk parameters.

\textbf{Survey-specific steps.} Three steps differ between the surveys. (i) Source-free pixels are defined by the pipeline detection mask for Rubin. Roman cutouts have no such mask, so we detect sources in each filter with the same threshold and enlarge them by 3 pixels before measuring the background. (ii) The Rubin mask also flags saturated pixels, cosmic rays, and other defects, whereas the Roman dataset provides a single validity flag. (iii) If fewer than 500 source-free pixels remain, for Rubin we use the median background and noise of up to 1,000 stamps processed together from the same sky patch; for Roman we mark the filter as unavailable. Roman cutouts are cropped from 160 to 128 pixels, and we keep the native pixel scale of each dataset.
\par}

\subsection{Dataset Statistics}
\label{sec:dataset_statistics}

{\revcolor
\textbf{Rubin.} Astreon-Rubin is pretrained on 1,646,048 stamps from five DP1 fields. We hold out the other two fields entirely: the Low Ecliptic Latitude Field and the Seagull Nebula field. Holding out whole fields prevents overlapping stamps from appearing on both sides of the split.

\textbf{Roman.} Astreon-Roman is pretrained on approximately 1.495 million stamps from four fields. We exclude Abell 3128 from pretraining.
%We hold out Abell 3128 entirely, because we use that field for Roman-specific evaluation. 
Of the 2,551,662 preprocessed stamps, 1,482 (0.06\%) have no available filter and are excluded.

Filter coverage is uneven (\cref{tab:roman}). F158 is present for 98.5\% of the pretraining stamps, whereas F087 is present for 6.9\%, all from NGC 1433. A stamp has 3.7 filters on average. Most stamps (73.1\%) have four filters, 13.2\% have only one, and 6.9\% have seven. Some filter pairs, such as F129 and F146, are never observed together. Combining different filter sets is therefore a requirement of the data and not only a robustness test.
\par}

\section{Method}
\label{sec:method}

\begin{figure*}[t]
  \centering
  \includegraphics[width=\textwidth]{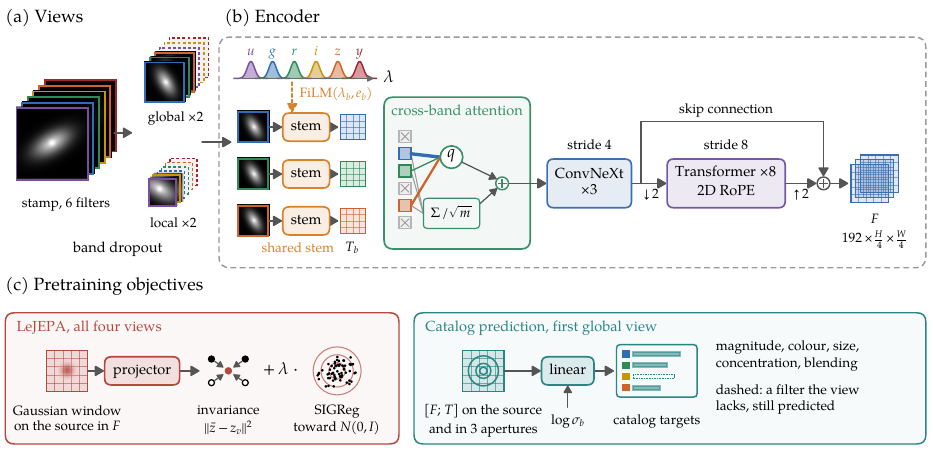}
  \caption{Astreon. (a) Each stamp yields two global views ($112^2$ pixels) and two local views ($56^2$ pixels), each rotated by a multiple of $90^\circ$, optionally reflected, and cropped. Band dropout keeps a random subset of the available filters in each view independently (dashed tiles are removed filters). (b) One stem, shared by all filters and conditioned on the effective wavelength $\lambda_b$ and a filter embedding $e_b$ through FiLM, maps each filter present to band tokens $T_b$. At every position, a learned query $q$ attends to the filters present (line width indicates the attention weight), and the result is added to their sum divided by $\sqrt{m}$ and normalized. ConvNeXt blocks at stride 4, transformer blocks with 2D RoPE at stride 8, and a skip connection give the feature map $F$. (c) LeJEPA pools $F$ with a Gaussian window on the central source in all four views, pulls every embedding toward the mean of the two global ones (filled dots), and regularizes all embeddings toward $N(0, I)$ with SIGReg. A linear head reads $[F;\,T]$ on the source and in apertures of 3, 6, and 12 pixels, together with the noise level $\sigma_b$ of each filter, and predicts the catalog measurements of the source from the first global view, including those in filters that the view lacks. Only the encoder is kept after pretraining.}
  \label{fig:architecture}
\end{figure*}

Astreon maps a stamp with any subset of filters to a spatial feature map (Figure~\ref{fig:architecture}), a convolutional stem shared by all filters encodes each available filter on its own, conditioned on its effective wavelength. At every position, cross-band attention combines the filters that are present into one token, and a convolutional and transformer trunk relates the tokens across the stamp. We pretrain the encoder with LeJEPA \cite{balestriero2025lejepa} on embeddings of the central source, with band dropout across views and an auxiliary prediction of catalog measurements. Appendix~\ref{app:architecture} gives the full architecture.

\subsection{Wavelength-conditioned band tokenizer}
\label{sec:method-tokenizer}

A stamp from a survey with $K$ filters consists of images $x_b\in\mathbb{R}^{H\times W}$ normalized as in Equation~(\ref{eq:asinh}) and an availability mask $a\in\{0,1\}^K$. We write $\mathcal{B}=\{b : a_b=1\}$ for the available filters and $m=|\mathcal{B}|$ for their number. Each $x_b$ with $b\in\mathcal{B}$ passes through the same stem, which maps it to a feature map $h_b$ with $C=96$ channels at a quarter of the input resolution. The stem distinguishes the filters through a feature-wise linear modulation \citep[FiLM;][]{perez2018film},
\begin{equation}
  \begin{gathered}
  \tilde h_b = (1+\gamma_b)\odot h_b + \beta_b, \\
  [\gamma_b, \beta_b] = \mathrm{MLP}\bigl(\psi(\log\lambda_b)\bigr) + e_b ,
  \end{gathered}
  \label{eq:film}
\end{equation}
where $\psi$ is a Fourier encoding \citep{tancik2020fourier} of the log effective wavelength and $e_b\in\mathbb{R}^{2C}$ is a learned embedding of the filter. The wavelength places a filter relative to the others, and $e_b$ can capture what the wavelength does not, such as the bandwidth or the instrument response. Both terms start at zero, so every filter starts with the same stem. This combines the wavelength conditioning of DOFA \citep{xiong2024dofa} with the learned channel embedding of ChannelViT \citep{bao2024channelvit}. Two ConvNeXt blocks follow and give the band tokens $T_b$.

Since the stem sees one filter at a time, its cost grows linearly with $m$ and its weights do not depend on which filters are present. A new filter needs only a wavelength and an embedding.

\subsection{Cross-band attention}
\label{sec:method-aggregation}

At each position $p$ of the stride-4 grid, one learned query $q$ attends to the tokens $t_{b,p}$ of the available filters,
\begin{equation}
  \begin{gathered}
  f_p = \mathrm{LN}\Bigl(\frac{W_R}{\sqrt{m}}\sum_{b\in\mathcal{B}} t_{b,p}
        + W_O \sum_{b\in\mathcal{B}} \alpha_{b,p}\,W_V t_{b,p}\Bigr), \\
  \alpha_{b,p} = \operatorname*{softmax}_{b\in\mathcal{B}} \bigl(q^{\top} W_K t_{b,p}/\sqrt{d}\bigr),
  \end{gathered}
  \label{eq:band-attention}
\end{equation}
shown here for one head (we use four). The softmax runs only over $\mathcal{B}$, so the operation accepts any non-empty subset of filters in any order. The first term acts like a stack of the filters. If the background in each band token has unit variance and is independent between filters, the factor $1/\sqrt{m}$ keeps it at unit variance for any number of filters. The attention term can weight the filters differently at each position, for example toward the filters in which a source is detected.

\subsection{Spatial trunk}
\label{sec:method-trunk}

Three ConvNeXt blocks process the combined map at stride 4. The map is then downsampled to stride 8, where eight transformer blocks with an axial two-dimensional rotary position embedding \citep{su2023roformerenhancedtransformerrotary} relate all positions. The rotary embedding makes attention depend only on relative offsets, so the encoder applies to crops and stamps of any size. The transformer output is upsampled and added to the stride-4 map, which gives the feature map $F\in\mathbb{R}^{192\times H/4\times W/4}$. The encoder has 15.8M parameters, 90\% of them in the transformer (Table~\ref{tab:architecture}). Neither the noise level nor the PSF is an input.

\subsection{Pretraining objective}
\label{sec:method-objective}

\paragraph{Views and band dropout.} From each stamp we draw two global views of $112\times112$ pixels and two local views of $56\times56$ pixels, each with a random rotation by a multiple of $90^\circ$, an optional reflection, and a crop at an integer offset. These operations move whole pixels, so the views keep the pixel scale and the noise properties of the stamp. Each view then keeps a random number $n\sim\mathcal{U}\{1,\dots,m\}$ of randomly chosen available filters, and the other filters are set to zero. The two global views therefore usually contain different filters.

\paragraph{Source-centered LeJEPA.} A stamp is centered on its target, but the field also contains neighbors and sky. We therefore embed each view $v$ by a Gaussian-weighted mean of the feature map around the stamp center $c_v$,
\begin{equation}
  s_v = \sum_p w_{v,p}\, F_{v,p}, \qquad
  w_{v,p} \propto \exp\!\bigl(-\lVert p-c_v\rVert^2/2\sigma^2\bigr),
  \label{eq:pooling}
\end{equation}
with $\sigma=16$ input pixels ($3.2''$ for Rubin), and map $s_v$ to $z_v=g(s_v)$ with an MLP projector $g$. LeJEPA \citep{balestriero2025lejepa} pulls every view toward the mean $\bar z$ of the global views and regularizes the distribution of all embeddings toward an isotropic Gaussian,
\begin{equation}
  \mathcal{L}_{\mathrm{LeJEPA}} = \underbrace{\frac{1}{V}\sum_{v=1}^{V}
  \bigl\lVert \bar z - z_v\bigr\rVert^2}_{\mathcal{L}_{\mathrm{inv}}}
  \;+\; \lambda\,\underbrace{\frac{1}{S}\sum_{j=1}^{S}\mathrm{EP}\bigl(u_j^{\top} Z\bigr)}_{\mathcal{L}_{\mathrm{SIGReg}}},
  \label{eq:lejepa}
\end{equation}
averaged over the batch, where EP is the Epps--Pulley normality statistic of the embeddings $Z$ projected onto $S=1024$ random unit directions $u_j$. As in LeJEPA, there is no teacher network, moving average, or stop-gradient.

\paragraph{Catalog prediction from partial views.} The invariance term asks views with different filters to agree. As discussed in Section~\ref{sec:ssl_astronomy}, this can remove information that requires several filters, such as color. We counter this with a linear head that predicts catalog measurements of the target from the first global view. The head reads the features $[F;T]$ averaged over the target segment (Section~\ref{sec:preprocessing}) and over disks of radius 3, 6, and 12 pixels around it, together with the noise level of each filter. Its targets $y$ include the magnitude, size, concentration, and blending of the source in every filter and the colors between adjacent filters (Appendix~\ref{app:catalog}). The targets do not depend on band dropout, so the head must also predict measurements in filters that the view does not contain. With $\mu_{q}=1$ for targets that are measured, the loss is
\begin{equation}
  \mathcal{L}_{\mathrm{cat}} = \frac{\sum_{q} \mu_{q}\,(\hat y_{q}-y_{q})^2}{\sum_{q}\mu_{q}} ,
  \qquad
  \mathcal{L} = \mathcal{L}_{\mathrm{LeJEPA}} + w_{\mathrm{cat}}\,\mathcal{L}_{\mathrm{cat}},
  \label{eq:catalog}
\end{equation}
with $w_{\mathrm{cat}}=0.25$. Because the head is linear, the measurements must be linearly decodable from the encoder features.

% Formal problem definition and input representation.
% Overview of the tokenizer, encoder, and pretraining heads.

\section{Experimental Setup}
\label{sec:experiments}

\subsection{Pretraining}
%\subsection{Pretraining and Baselines}

% Training configuration and computational budget.
% Self-supervised baselines and published training recipes.
% Existing astronomical foundation models.

% \paragraph{Baseline configurations.}
% We adopt the training recipes described in the original  publications for each self-supervised method, retaining their respective objectives and augmentation strategies wherever applicable. We restrict modifications to those required by the input representation and computational budget. We do not perform dataset-specific hyperparameter optimization for the baseline methods.

% Certain augmentation strategies, particularly the random resized cropping used in SimCLR, may be suboptimal for object-centered astronomical images, as independently sampled views may exclude the central source. Our comparison therefore characterizes the performance of the published recipes under the experimental conditions considered here.

\label{sec:pretraining_setup}

We pretrain Astreon-Rubin and Astreon-Roman separately, each from random initialization, with the same architecture, objective, and hyperparameters. The two runs differ only in their data (\cref{sec:pretraining_data}), in the filters and wavelengths given to the tokenizer, and in the catalog targets (Appendix~\ref{app:catalog}). Each model is trained for 30 epochs with AdamW \citep{loshchilov2019adamw} at a batch size of 512, which gives 96,420 steps for Rubin and 87,600 for Roman. The learning rate rises linearly to $10^{-3}$ over the first two epochs and then follows a cosine decay to 10\% of its peak. Each run used a single NVIDIA H200 NVL GPU and took 20.9 hours for Rubin and 18.8 hours for Roman. We evaluate the weights from the final step, so no downstream result influenced the choice of checkpoint. Appendix~\ref{app:hparams} lists all settings.

\subsection{Downstream Evaluation}

% Downstream datasets and scientific tasks.
% Linear probing, fine-tuning, and LoRA.
% Evaluation metrics and statistical uncertainty.

%We evaluate Astreon-Rubin and Astreon-Roman on four scientific tasks spanning classification, regression, segmentation, and candidate ranking. 
We evaluate Astreon-Rubin and Astreon-Roman on three tasks spanning classification, regression, and segmentation. We compare both models with AION-1 Base \citep{parker2025aion} across all three tasks and include additional baselines specific to each task. We plan to report strong lens finding results in the next revision. \Cref{tab:downstream_tasks} summarizes the evaluation.

\begin{table*}[t]
\centering
\caption{Downstream tasks, datasets, and evaluation metrics. 
Astreon-Rubin, Astreon-Roman, and AION-1 Base are evaluated 
on all three tasks. Additional baselines are listed separately 
for each task.}
\label{tab:downstream_tasks}
\small
\setlength{\tabcolsep}{5pt}
\renewcommand{\arraystretch}{1.2}
\begin{tabular*}{\textwidth}{@{\extracolsep{\fill}}llll@{}}
\toprule
\textbf{Task} & \textbf{Dataset} & \textbf{Additional baselines} 
& \textbf{Metrics} \\
\midrule

Galaxy morphology 
& \href{https://huggingface.co/datasets/astronolan/galaxy10-aion}{Galaxy10}
& DINOv2, ZooBot, EfficientNet-B3
& Accuracy, Macro-F1 \\

Physical property estimation
& \href{https://huggingface.co/datasets/OneAstronomy/provabgs-galaxy-estimation}{PROVABGS}
& AstroCLIP, DINOv2, ConvNeXt-Tiny
& $R^2$ \\

Structural segmentation
& \href{https://huggingface.co/datasets/astronolan/gz3d-aion-replication-attempt}{Galaxy Zoo 3D}
& Residual U-Net
& Mean IoU \\

Strong lens finding \textit{(planned)}
& \href{https://huggingface.co/datasets/astronolan/lens-retrieval-ls-embeddings}{Legacy Surveys}
& AstroCLIP, DINOv2
& AP, Recall@1\%, Recall@5\% \\

\bottomrule
\end{tabular*}
\end{table*}

\paragraph{Data.}
The three tasks evaluated here use $96 \times 96$ pixel cutouts in $g$, $r$, $i$, and $z$ from the DESI Legacy Imaging Surveys \citep{dey2019legacy} at $0.262''$ per pixel. Neither Astreon model was pretrained on this survey. Galaxy10 has ten morphological classes based on Galaxy Zoo votes \citep{walmsley2022decals}. We use 6,403 galaxies for training, 712 for validation, and 796 for testing. PROVABGS \citep{hahn2023provabgs} provides redshift, stellar mass, age, metallicity, and specific star formation rate for 87,222 training, 10,905 validation, and 10,903 test galaxies. Galaxy Zoo 3D \citep{masters2021gz3d} provides masks of spiral arms and bars drawn by volunteers. We train on 2,839 galaxies, set the segmentation threshold on 142, and test on 568, of which 473 have spiral arms and 349 have a bar. We exclude every object within $40''$ of a source in either pretraining dataset.

\paragraph{Inputs.}
Every encoder receives the same cutouts in the input format that it expects (\cref{tab:inputs}). For Astreon, we divide each filter by a single noise level per dataset and apply the arcsinh function, without subtracting a background. This differs from pretraining, where each stamp was normalized on its own (\cref{sec:preprocessing}), and preserves the relative brightness of the galaxies. The tokenizer receives the wavelengths of the Legacy Survey filters, and we interpolate the filter embeddings $e_b$ between the nearest pretraining filters. No weight is updated.

\paragraph{Probes on frozen features.}
All pretrained encoders stay frozen. For encoders that return a feature map (Astreon, AION-1, and DINOv2; \citealp{oquab2023dinov2}), we average the map with the Gaussian window of \cref{eq:pooling} ($\sigma = 16$ pixels). On the validation data, this window matched or exceeded the spatial mean for each of these encoders on Galaxy10 and PROVABGS (\cref{tab:pooling}). AstroCLIP and ZooBot \citep{walmsley2023zoobot} provide their own output vector. We fit two probes on Galaxy10, a logistic regression and a multilayer perceptron (MLP) with one hidden layer of 256 units, and an MLP on PROVABGS. For Galaxy Zoo 3D, a small convolutional decoder maps the frozen feature map to the two masks, and we average the intersection over union (IoU) over the test galaxies that have the structure. All hyperparameters are selected on validation data, and MLP and decoder scores are averages over three seeds.

\paragraph{Networks trained from scratch.}
As supervised references, we train EfficientNet-B3 \citep{tan2019efficientnet} on Galaxy10, ConvNeXt-Tiny \citep{liu2022convnext} on PROVABGS, and a residual U-Net \citep{walmsley2023zoobot3d} on Galaxy Zoo 3D from random initialization, on the same training galaxies and with three seeds each.

\paragraph{Uncertainty.}
Square brackets denote 95\% intervals from 5,000 bootstrap resamples of the sky regions of the test objects, with the fitted models held fixed. All models share the same resamples, so differences between models are paired. The intervals do not include the variation between pretraining runs, since each model was pretrained once.

\ifshowpending
\paragraph{Strong lens finding.}
% PENDING (lens finding): the protocol below holds for all of our runs. Add once verified: sample sizes and image scaling.
We rank galaxies by how likely they are to be a strong gravitational lens. A logistic regression learns from matched groups of one known candidate and four galaxies of similar brightness and size, using three of five sky folds for training and one for validation, and then ranks every galaxy in the remaining fold. We report average precision (AP) and the share of known candidates among the first 1\% and 5\% of the ranked list. Galaxies without a lens label count as non-lenses, although a few may be undiscovered lenses.
\fi

\subsection{Cross-Survey Transfer and Robustness}
\label{sec:transfer_robustness}

\paragraph{Missing filters.}
We remove filters from the Galaxy10 images before encoding, from $griz$ to $grz$, $gr$, and $r$ alone, and compare three ways of fitting the logistic regression. The \emph{fixed} probe is trained on $griz$ and applied to every filter set without refitting. The \emph{separate} probes are trained and tested on the same filter set. The \emph{joint} probe is a single classifier trained on all four filter sets, with the same total weight for every galaxy. We also fit a joint probe that never sees $r$ alone.

\paragraph{Label efficiency.}
We train the Galaxy10 probes on nested, stratified subsets of 1\%, 5\%, 10\%, 25\%, and 50\% of the training galaxies and average over ten draws. All subsets use the full validation set to select hyperparameters.

\paragraph{Direct cross-survey transfer.}
We pair images of 1,556 galaxies from the Dark Energy Camera
Legacy Survey (DECaLS) and Pan-STARRS1 (PS1)
\citep{dey2019legacy,chambers2016panstarrs}. We use Galaxy Zoo
DECaLS labels \citep{walmsley2022decals} to distinguish smooth
from featured galaxies in a sample of 607 galaxies and to
detect bars in a disjoint sample of 949.

For each task, we group galaxies by sky position and assign
the groups to five folds. We standardize the frozen features
and fit a logistic regression using only DECaLS $grz$ images
from four folds. We keep the standardization and classifier
fixed when evaluating DECaLS $grz$, PS1 $grz$, and PS1 $grizy$
images of the same held-out galaxies. For comparison, we refit
the standardizer and classifier on PS1 training images for
each filter set. We report the mean area under the receiver
operating characteristic curve (AUROC) across folds.

\ifshowpending
\paragraph{Fusion of registered images.}
\pendingbox{2.2cm}{Setup of the fusion experiment}
\fi

\ifshowpending
\paragraph{Transfer between surveys.}
% PENDING (survey transfer): surveys, matched sample, tasks, folds.
\pendingbox{2.2cm}{Setup of the survey transfer experiment}

\paragraph{Fusion of registered images.}
% PENDING (fusion): instruments, matched sample, inputs compared, folds.
\pendingbox{2.2cm}{Setup of the fusion experiment}
\fi

\section{Results}
\label{sec:results}

\begin{table*}[t]
\centering
\caption{Downstream results on Legacy Survey images. Pretrained encoders are frozen. Weights are those used at inference, in millions. Accuracy and macro-F1 are in percent, for the linear or the MLP probe. The PROVABGS score is the mean $R^2$ over five properties. IoU is averaged over the test galaxies with the structure. $^\dagger$Trained from scratch on each task. Appendix~\ref{app:results} gives the intervals.}
\label{tab:main_results}
\small
\begin{tabular}{@{}lrcccccc@{}}
\toprule
 & & \multicolumn{3}{c}{Galaxy10} & PROVABGS & \multicolumn{2}{c}{Galaxy Zoo 3D} \\
\cmidrule(lr){3-5}\cmidrule(lr){6-6}\cmidrule(l){7-8}
Model & Weights & Acc.\ (linear) & Acc.\ (MLP) & F1 (linear) & Mean $R^2$ & Arm IoU & Bar IoU \\
\midrule
Astreon-Rubin & 15.8 & 78.3 & 75.9 & 75.4 & 0.543 & 0.696 & 0.506 \\
Astreon-Roman & 15.8 & 76.0 & 69.8 & 72.9 & 0.513 & 0.694 & 0.509 \\
AION-1 Base & 129.7 & 83.2 & 81.5 & 80.5 & 0.567 & 0.693 & 0.506 \\
AstroCLIP & 315.5 & -- & -- & -- & 0.570 & -- & -- \\
DINOv2 & 1{,}134.8 & 82.3 & 81.8 & 79.9 & 0.506 & -- & -- \\
ZooBot & 15.0 & 89.8 & 89.2 & 86.8 & -- & -- & -- \\
\midrule
EfficientNet-B3$^\dagger$ & 10.7 & -- & 86.4 & -- & -- & -- & -- \\
ConvNeXt-Tiny$^\dagger$ & 27.8 & -- & -- & -- & 0.633 & -- & -- \\
Residual U-Net$^\dagger$ & 7.2 & -- & -- & -- & -- & 0.694 & 0.525 \\
\bottomrule
\end{tabular}
\end{table*}

\subsection{Morphology, Physical Properties, and Segmentation}
\label{sec:results_downstream}

\Cref{tab:main_results} compares all models. Appendix~\ref{app:results} gives the intervals of every score and the paired differences.

\paragraph{Galaxy morphology.}
With a linear probe on Galaxy10, Astreon-Rubin reaches an accuracy of 78.3\% and Astreon-Roman 76.0\%, compared with 83.2\% for AION-1 Base. The differences from AION-1 are $-4.9$ points $[-7.9, -2.0]$ for Rubin and $-7.2$ points $[-10.1, -4.3]$ for Roman. DINOv2, which was pretrained on natural images and is about 70 times larger than Astreon, reaches 82.3\%. ZooBot is the most accurate encoder (89.8\%), but it was trained on the answers of Galaxy Zoo volunteers for images of the same survey. An EfficientNet-B3 trained from scratch reaches 86.4\%, more than any of the self-supervised encoders.

\paragraph{Physical properties.}
On PROVABGS, Astreon-Rubin reaches a mean $R^2$ of 0.543, which is 0.024 $[0.019, 0.030]$ below AION-1 Base (0.567), with an encoder of about one eighth the size (15.8 against 129.7 million parameters). Astreon-Roman reaches 0.513, and AstroCLIP 0.570. The gap between Rubin and AION-1 is smallest for redshift (0.019) and largest for stellar mass (0.031; \cref{tab:provabgs}). A ConvNeXt-Tiny trained from scratch on the 87,222 training galaxies again scores highest (0.633).

The readout matters for these results. Replacing the spatial mean with the Gaussian window raises the mean $R^2$ from 0.439 to 0.543 for Astreon-Rubin and from 0.441 to 0.513 for Astreon-Roman, while AION-1 stays at 0.567 (\cref{tab:pooling}). DINOv2 also improves, from 0.451 to 0.506, so part of the gain may come from giving less weight to the sky around the galaxy. For Astreon, the window is also the one used in the LeJEPA loss, which never acts on the spatial mean. We therefore recommend Gaussian pooling when using Astreon features.

\paragraph{Structural segmentation.}
On Galaxy Zoo 3D, the three pretrained encoders lie within 0.004 IoU of each other on spiral arms and on bars. The U-Net trained from scratch is level with them on arms (0.694) and slightly higher on bars (0.525 against 0.506 to 0.509). This benchmark therefore does not separate the encoders, and it does not show a benefit of pretraining at this training set size.

\paragraph{Rubin and Roman pretraining.}
Astreon-Rubin scores higher than Astreon-Roman on physical properties, by 0.030 $[0.025, 0.034]$ in mean $R^2$, and with the MLP probe on Galaxy10, by 6.2 points $[3.6, 8.7]$. With the linear probe on Galaxy10, the difference of 2.3 points $[-0.5, 5.0]$ is not conclusive, and segmentation shows none. The Rubin data are closer to the test images in wavelength coverage and pixel scale: the $g$ band lies outside the range of the Roman filters, and the Roman pixels are almost five times finer than those of the Legacy Surveys. The two pretraining datasets also differ in depth and in the selection of sources, so this comparison does not isolate a single cause.

\ifshowpending
\subsection{Strong Lens Finding}
\label{sec:results_lens}

% PENDING (lens finding): fill the table and add the text once the numbers are verified.
\begin{table}[t]
\centering
\caption{Strong lens finding. Average precision (AP) and recall of known lens candidates among the first 1\% and 5\% of the ranked galaxies.}
\label{tab:lens}
\small
\begin{tabular*}{\columnwidth}{@{\extracolsep{\fill}}lccc@{}}
\toprule
Model & AP & Recall@1\% & Recall@5\% \\
\midrule
Astreon-Rubin & & & \\
Astreon-Roman & & & \\
AION-1 Base & & & \\
AstroCLIP & & & \\
DINOv2 ViT-g/14 & & & \\
\bottomrule
\end{tabular*}
\end{table}
\pendingbox{2.2cm}{Text on the lens finding results}
\fi

\subsection{Robustness to Missing Filters}
\label{sec:results_filters}

\begin{figure*}[t]
\centering
\includegraphics[width=\textwidth]{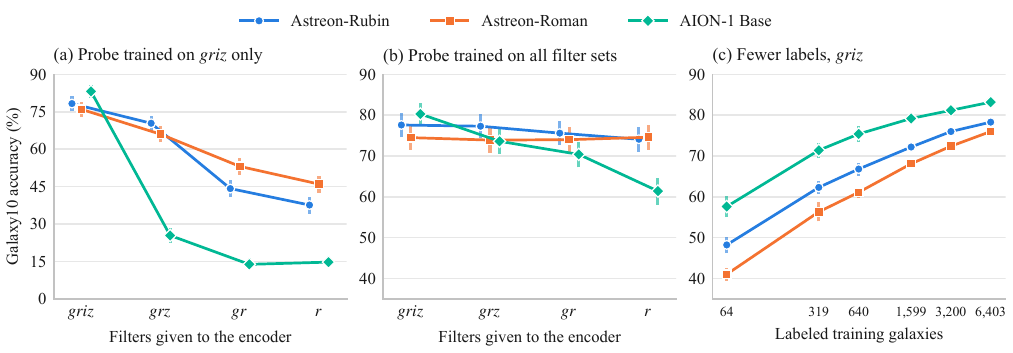}
\caption{Robustness on Galaxy10. (a) Accuracy of a linear probe trained on $griz$ when filters are removed from the input. (b) Accuracy of one linear probe trained on all four filter sets. Bars in (a) and (b) are 95\% intervals. (c) Accuracy of a linear probe on $griz$ against the number of labeled training galaxies. Bars show the standard deviation over ten draws. The vertical axes of (b) and (c) start at 35\%, and points in (a) and (b) are shifted horizontally for legibility.}
\label{fig:robustness}
\end{figure*}

\Cref{fig:robustness} shows the effect of removing filters. With the joint probe, reducing the input from $griz$ to $r$ alone changes the accuracy of Astreon-Rubin from 77.6\% to 74.1\% and that of Astreon-Roman from 74.5\% to 74.6\%. AION-1 Base falls from 80.3\% to 61.4\%. It is the most accurate encoder on $griz$, but on $r$ alone both Astreon models exceed it by more than 12 points, and the intervals do not overlap (\cref{tab:filters}). Separate probes for each filter set give the same picture, with 75.6\% for Rubin, 74.7\% for Roman, and 64.9\% for AION-1 on $r$. The $r$-band features of Astreon therefore retain most of the information that this task requires.

A probe that has only seen $griz$ is a harder test, because the features must also stay in the same place when filters disappear. No encoder passes it fully. On $r$ alone, accuracy falls to 37.6\% for Rubin and 46.0\% for Roman, and to 14.7\% for AION-1, which already drops to 25.4\% when only $i$ is removed. The exact values depend on the regularization of the probe. For all regularization strengths that we tried, Rubin stays between 37.6\% and 59.3\%, Roman between 46.0\% and 50.9\%, and AION-1 between 11.2\% and 21.9\% (\cref{tab:strengths}). A joint probe that never sees $r$ alone reaches 54.5\%, 66.5\%, and 22.4\% on it, respectively. In practice, a classifier that will meet incomplete filter coverage should therefore be trained on incomplete filter sets.

These tests compare complete models, so they do not show whether the tokenizer, cross-band attention, or band dropout is responsible for the difference. All filter sets contain $r$, and Galaxy10 classes depend mainly on shape. Tasks that rely on color may lose more when filters are missing.

\subsection{Label Efficiency}
\label{sec:results_labels}

AION-1 Base is the most accurate of the three encoders at every number of labels (\cref{fig:robustness}c). With 64 labeled galaxies, a linear probe reaches $57.6 \pm 2.6$\% on AION-1, $48.2 \pm 2.0$\% on Astreon-Rubin, and $41.0 \pm 1.6$\% on Astreon-Roman. The gap between AION-1 and Rubin narrows from 9.4 points with 64 labels to 4.9 points with all 6,403. Astreon-Rubin is ahead of Astreon-Roman throughout, by 7.2 points with 64 labels and 2.3 points with all of them. The MLP probe gives the same order (\cref{tab:labels}).

\subsection{Direct Cross-Survey Transfer}
\label{sec:results_transfer}

\begin{table*}[t]
\centering
\caption{Direct cross-survey transfer from DECaLS to
Pan-STARRS1 (PS1). We report mean AUROC across five sky
folds. The first three scores in each row use the same
classifier and feature standardization fitted on DECaLS
$grz$. The final two use separate classifiers fitted on
PS1 training images. All five scores refer to the same
held-out galaxies.}
\label{tab:direct_transfer}
\small
\setlength{\tabcolsep}{3pt}
\renewcommand{\arraystretch}{1.2}
\begin{tabular*}{\textwidth}
{@{\extracolsep{\fill}}llccccc@{}}
\toprule
& & \multicolumn{3}{c}{Fitted on DECaLS $grz$}
  & \multicolumn{2}{c}{Refitted on PS1} \\
\cmidrule(lr){3-5}\cmidrule(l){6-7}
Task & Encoder & DECaLS $grz$ & PS1 $grz$ & PS1 $grizy$
& PS1 $grz$ & PS1 $grizy$ \\
\midrule
Smooth or featured
& Astreon-Rubin & 0.995 & 0.957 & 0.976 & 0.982 & 0.985 \\
& Astreon-Roman & 0.989 & 0.875 & 0.879 & 0.983 & 0.979 \\
& AION-1 Base   & 0.978 & 0.945 & 0.855 & 0.957 & 0.983 \\
\midrule
Bar detection
& Astreon-Rubin & 0.842 & 0.773 & 0.721 & 0.885 & 0.888 \\
& Astreon-Roman & 0.845 & 0.725 & 0.672 & 0.853 & 0.846 \\
& AION-1 Base   & 0.836 & 0.790 & 0.717 & 0.804 & 0.920 \\
\bottomrule
\end{tabular*}
\end{table*}

Table~\ref{tab:direct_transfer} reports direct transfer from DECaLS to PS1. On PS1 $grz$, the paired 95\% intervals for the AUROC differences between Astreon-Rubin and AION-1 Base include zero for both tasks. On PS1 $grizy$, Astreon-Rubin achieves an AUROC of 0.976 for smooth versus featured galaxies and 0.721 for bar detection, compared with 0.855 and 0.717 for AION-1 Base.

We mapped PS1 $grz$ to the DES channels of AION-1 Base and PS1 $grizy$ to its Hyper Suprime-Cam (HSC) channels. This comparison therefore varies both filter coverage and input mapping. Appendix~\ref{app:downstream} reports the mapping control and paired intervals.

\ifshowpending
\subsection{Transfer Between Surveys}
\label{sec:results_transfer}
% PENDING (survey transfer): table or figure, then text.
\pendingbox{4.5cm}{Survey transfer results}

\subsection{Fusion of Registered Images}
\label{sec:results_fusion}
% PENDING (fusion): table or figure, then text.
\pendingbox{4.5cm}{Fusion results}
\fi

\section{Discussion}
\label{sec:discussion}

The Galaxy10 results distinguish the information retained by
an encoder from the ability of a classifier to use that
information under changes in filter coverage. With the
Astreon-Rubin encoder held fixed, training a classifier across
all four filter configurations raised $r$-band accuracy from
37.6\% to 74.1\%, close to the 75.6\% obtained by training
exclusively on $r$. These results suggest that a single
classifier can accommodate incomplete observations when its
training data reflect the variation in filter coverage
encountered at inference.

The extent to which a classifier transfers across surveys
depends on the morphological distinction of interest.
Astreon-Rubin retained much of its ability to distinguish
smooth from featured galaxies on Pan-STARRS1 without
refitting. Bar detection benefited considerably more from
refitting on the target survey. Since the labels were
derived from DECaLS observations, this experiment measures
how reliably a second survey recovers morphological
classifications established in the first.

Astreon-Rubin approached the performance of AION-1 Base on
physical property estimation with approximately one eighth
of the encoder parameters. The choice of spatial pooling
substantially affected this comparison. On PROVABGS, Gaussian
pooling improved the mean $R^2$ of Astreon-Rubin by 0.104,
more than four times the remaining difference between the
two encoders. This sensitivity illustrates the importance
of accounting for the spatial distribution of the source
when evaluating frozen representations.

\paragraph{Limitations and future work.}
The present evaluation compares pretrained models that differ in architecture, training objectives, and pretraining data. Isolating the contribution of each factor requires controlled experiments. In a subsequent revision, we plan to pretrain SimCLR, DINO, and MAE on the same astronomical datasets under comparable computational budgets. We will also examine the individual contributions of wavelength conditioning, cross-band attention, band dropout, and auxiliary supervision. Further experiments will investigate the dependence of transfer performance on model capacity and training duration.

\section{Conclusion}
\label{sec:conclusion}

% We presented Astreon, a self-supervised encoder for multi-band astronomical images that accepts any subset of a survey's filters, and pretrained it separately on Rubin DP1 and on Roman commissioning images. We evaluated both models with frozen weights on images from a survey that neither had seen. Their main strength is robustness to missing filters. With a single linear probe trained across filter sets, both models keep an accuracy of about 74\% on Galaxy10 when only the $r$ band is available, compared with 61.4\% for AION-1 Base. With all four filters, AION-1 is more accurate on galaxy morphology at every number of labels and on physical properties, where Astreon-Rubin comes within 0.024 in mean $R^2$ with an encoder of about one eighth the size. The segmentation benchmark does not separate the models. Networks trained from scratch on the full training sets remain ahead of all self-supervised encoders on morphology and physical properties. Controlled ablations will have to show which parts of the design provide the robustness, and whether larger Astreon models close the remaining gap.
% PENDING: one sentence each on lens finding, survey transfer, and fusion once their results are verified.

Astronomical surveys differ in the wavelengths they observe and in
the filters available for each source. We introduced Astreon to study
whether a common architecture can accommodate these differences while
retaining information relevant to scientific inference. We pretrained
two instances independently, on Rubin DP1 and on Roman commissioning
observations, and evaluated their frozen representations on images
from the DESI Legacy Imaging Surveys and Pan-STARRS1.

Both models retained substantial morphological information under
incomplete filter coverage. On Galaxy10, a single linear classifier
trained across four filter configurations achieved an accuracy of
74.1\% with Astreon-Rubin and 74.6\% with Astreon-Roman when only
the $r$ band was available, compared with 61.4\% for AION-1 Base.
Across the four configurations, the accuracy of a single classifier
on either Astreon encoder remained within 1.7 percentage points of
classifiers trained separately for each configuration.

The relative performance of the encoders depended on the
observations available. AION-1 Base achieved higher accuracy with
complete filter coverage and required fewer labeled training
examples to reach a given classification accuracy. On galaxy
property estimation, Astreon-Rubin approached its performance
with approximately one eighth of the encoder parameters.

%\PR{Pending: Add findings from cross-survey transfer and fusion experiments}

With Astreon-Rubin, refitting the classifiers and feature standardizers on five-band Pan-STARRS1 images raised AUROC from 0.976 to 0.985 for smooth versus featured galaxies and from 0.721 to 0.888 for bar detection.

These findings suggest that the evaluation of astronomical
foundation models should account for the variation in observing
conditions and filter coverage encountered in practice. Performance
on complete observations alone provides an incomplete measure of
the utility of a representation across astronomical surveys.

\section*{Data and Model Availability}

\paragraph{Pretraining data.}
Rubin Data Preview 1 (DP1) is available to Rubin data rights holders through the \href{https://data.lsst.cloud/}{Rubin Science Platform}. Access and redistribution are governed by the \href{https://rubinobservatory.org/for-scientists/data-policy}{Rubin Observatory Data Policy (RDO-013)}. The Roman WFI commissioning dataset is publicly available through the \href{https://huggingface.co/datasets/MaxRonce/MMU_Roman_WFI}{Multimodal Universe}.

\paragraph{Pretrained models.}
We will publicly release both pretrained models on Hugging Face.

\begin{itemize}
    \item \url{https://huggingface.co/DeepLense/Astreon-Rubin-22M}
    \item \url{https://huggingface.co/DeepLense/Astreon-Roman-22M}
\end{itemize}

Under DPOL-601 of the Rubin Observatory Data Policy, derived data products may be publicly distributed provided they cannot be used to reconstruct proprietary data products. The release of Astreon-Rubin will exclude the underlying DP1 images, catalog records, and per-object embeddings.

% \paragraph{Code.}
% The model implementation, pretraining configurations, and downstream evaluation scripts will be made publicly available at \url{https://github.com/pranath-reddy/DeepLense-Astreon}.

\section*{Acknowledgements}

% Rubin Observatory, NASA Roman, MAST, Multimodal Universe,
% computational resources, collaborators, and funding.

We thank Dr. Michael W. Toomey for his helpful discussions. We acknowledge support from Google through the Google Summer of Code (GSoC) program and Machine Learning for Science (ML4Sci), and computational resources provided by The University of Alabama.

This work uses proprietary Data Preview~1 observations from the NSF- and DOE-funded Vera C. Rubin Observatory, accessed through the Rubin Science Platform in accordance with Rubin's data rights and access policies.

We acknowledge NASA's Nancy Grace Roman Space Telescope commissioning programs 01049, 01060, 01061, 01084, and 01089, archived at the Mikulski Archive for Space Telescopes (MAST). We thank the Multimodal Universe Collaboration for curating and distributing the Roman imaging dataset.

\bibliography{references}
\bibliographystyle{icml2027}

%%%%%%%%%%%%%%%%%%%%%%%%%%%%%%%%%%%%%%%%%%%%%%%%%%%%%%%%%%%%%%%%%%%%%%%%%%%%%%%
%%%%%%%%%%%%%%%%%%%%%%%%%%%%%%%%%%%%%%%%%%%%%%%%%%%%%%%%%%%%%%%%%%%%%%%%%%%%%%%
% APPENDIX
%%%%%%%%%%%%%%%%%%%%%%%%%%%%%%%%%%%%%%%%%%%%%%%%%%%%%%%%%%%%%%%%%%%%%%%%%%%%%%%
%%%%%%%%%%%%%%%%%%%%%%%%%%%%%%%%%%%%%%%%%%%%%%%%%%%%%%%%%%%%%%%%%%%%%%%%%%%%%%%
\newpage
\appendix
\onecolumn
\section{Appendix}
\section{Architecture details}
\label{app:architecture}

\paragraph{Pixel encoding.} After Equation~(\ref{eq:asinh}), pixel values range from about $-3$ in the sky to above 10 in bright cores. If each filter entered as a single channel, the first convolution would map a brighter copy of the same profile to a longer feature vector pointing in nearly the same direction, and the layer normalizations in the ConvNeXt blocks and after cross-band attention would remove most of that difference. We therefore expand each pixel into six channels that saturate at different levels,
\begin{equation}
  \phi(x) = \bigl[\,x/3,\ \tanh x,\ s(2(x-1.5)),\ s(2(x-3)),\ s(2(x-5)),\ s(2(x-8))\,\bigr],
  \label{eq:pixel-encoding}
\end{equation}
where $s$ is the logistic function. The first channel follows the pixel value everywhere, $\tanh x$ resolves values near the noise level, and the four sigmoids switch on at $x = 1.5$, 3, 5, and 8, or roughly S/N 2, 10, 75, and 1500. Brightness then changes the direction of the feature vector, which normalization preserves. This is a smooth form of thermometer encoding \citep{buckman2018thermometer}.

\paragraph{Band stem.} The stem runs once for every available filter, so we keep it small (0.22M parameters) and reduce the resolution early: two $3\times3$ convolutions with stride 2 and a GELU between them map $\phi(x_b)$ to $C=96$ channels at stride 4. Cross-band attention then runs on 16 times fewer positions than the input has pixels. For FiLM, we center $\ell_b=\log\lambda_b$ on the mean over the survey's filters and divide by their range, so that the filters of any survey span the same interval. The Fourier features $\psi(\ell)=[\sin(\pi\omega_j\ell),\cos(\pi\omega_j\ell)]_{j=1}^{8}$, with frequencies $\omega_j$ spaced logarithmically between 1 and 8, let the modulation vary smoothly between neighboring filters while still separating them. The MLP has one hidden layer of width $C$ with a GELU. Its last layer and all $e_b$ start at zero, so training begins with one shared stem for all filters and adds filter-specific modulation only where it helps. Two ConvNeXt blocks with $7\times7$ depthwise convolutions follow, with a layer scale initialized to $10^{-6}$ so that each block starts close to the identity. The Rubin effective wavelengths are 367.1, 482.7, 622.3, 754.6, 869.1, and 971.2\,nm for $u$, $g$, $r$, $i$, $z$, and $y$.
For Astreon-Roman, they are 620, 869, 1060, 1293, 1464, 1577, 1842, and 2125\,nm for F062, F087, F106, F129, F146, F158, F184, and F213.

\paragraph{Cross-band attention.} Four heads with a combined width of 192 let the model weight the filters in more than one way at the same position, for example toward the filter with the highest S/N in one head and toward the bluest filters in another. The keys and values are linear maps of the band tokens. The query is a learned vector per head, shared by all positions and filter sets, so the result does not depend on the order in which the filters are given. A stamp with no available filter, which occurs only in downstream data, receives one zero token per position.

\paragraph{Spatial trunk.} Convolutions capture local structure cheaply at high resolution, whereas the cost of attention grows with the square of the number of tokens. We therefore keep three ConvNeXt blocks of width 192 at stride 4 and place the transformer at stride 8, where a layer normalization and a $2\times2$ convolution with stride 2 give 384 channels and 256 tokens for a 128-pixel stamp. The eight pre-norm transformer blocks have 8 heads and an MLP ratio of 4. The grid has at most 16 positions per axis, so we use a rotary base of 100 instead of the usual 10{,}000, which places more of the rotation frequencies at offsets that occur in a stamp. Each axis uses half of each head. The stochastic depth rate increases linearly from 0 to 0.05 over the blocks. After a final layer normalization, a $1\times1$ convolution projects the tokens to 192 channels, which are upsampled bilinearly to stride 4, added to the output of the ConvNeXt blocks, and normalized. This skip connection keeps the stride-4 detail that the apertures of the catalog head and dense tasks need, and adds the context from the transformer. Table~\ref{tab:architecture} lists the parameters of each component.

\begin{table}[h]
  \caption{Components of Astreon for a $128\times128$ stamp. The stem is applied to each available filter. The projector and the catalog head are used only during pretraining.}
  \label{tab:architecture}
  \centering
  \small
  \begin{tabular}{@{}lccr@{}}
    \toprule
    Component & Grid & Channels & Parameters \\
    \midrule
    Band stem (2 conv, FiLM, 2 ConvNeXt) & $32\times32$ & 96 & 0.22M \\
    Cross-band attention & $32\times32$ & 192 & 0.09M \\
    ConvNeXt blocks ($\times3$) & $32\times32$ & 192 & 0.92M \\
    Downsampling & $16\times16$ & 384 & 0.30M \\
    Transformer blocks ($\times8$) & $16\times16$ & 384 & 14.20M \\
    Upsampling and fusion & $32\times32$ & 192 & 0.07M \\
    \midrule
    Encoder & & & 15.80M \\
    Projector & & & 6.40M \\
    Catalog head & & & 0.21M \\
    \bottomrule
  \end{tabular}
\end{table}

\section{Pretraining views and heads}
\label{app:views}

\paragraph{Views.} The sky has no preferred orientation, so the eight rotations and reflections of the pixel grid (the dihedral group $D_4$) leave a stamp physically unchanged. We combine a random element of $D_4$ with a crop at a random integer offset and never resample the image, since interpolation would smooth the noise and correlate it between pixels, which the encoder could use to tell views apart. Pixels flagged as invalid (Section~\ref{sec:preprocessing}) are zero in all views. Band dropout draws $n$ uniformly from $\{1,\dots,m\}$ for each view independently and keeps a random subset of $n$ available filters, so every number of filters appears equally often, including the single-filter views that make up 13\% of the Roman stamps. Stamps with a single available filter keep it in every view. The position $c_v$ of the stamp center in each view follows from the crop and the symmetry, and can lie outside a local view, in which case the Gaussian window of Equation~(\ref{eq:pooling}) is centered outside the view.

\paragraph{Projector.} The projector is a linear layer from 192 to 512 dimensions followed by an MLP with two hidden layers of 2048 units, batch normalization, and ReLU, and an output of 512 dimensions. The LeJEPA terms act on its output, so the encoder features themselves are not forced to be invariant or Gaussian, and the projector is discarded after pretraining.

\paragraph{LeJEPA terms.} Global views contain most of the source and local views only part of it, so every view is pulled toward the mean of the two global embeddings of the same stamp. The invariance term averages the squared difference over views, stamps, and the 512 embedding dimensions. SIGReg is computed on all $VN$ embeddings of a batch ($V=4$) and prevents collapse without a teacher network. The $S=1024$ directions are drawn anew at every step, so that over training the test covers all directions, and the Epps--Pulley statistic is integrated over $t\in[0,3]$ with 17 quadrature nodes.

\section{Catalog targets}
\label{app:catalog}

\paragraph{Targets.} The targets cover the information that invariance across filter subsets may remove. For Astreon-Rubin they come from the DP1 Object catalog. Photometry is described by the PSF magnitude in each filter and the five colors between adjacent filters. The light profile is described by two concentration indices (the ratio of aperture fluxes within $0.6''$ and $1.2''$, and within $1.2''$ and $2.5''$), the ratio of model to PSF flux, which separates extended sources from point sources, the second-moment size relative to that of the PSF, the bulge and disk radii, and the S\'ersic index. Blending is described by the blendedness and the footprint area. With the two ellipticity components, these are 67 quantities. We exclude the ellipticities from the loss, because a rotation by $90^\circ$ or a reflection changes their sign while the target stays fixed, which leaves 55 targets.

\paragraph{Selection and scaling.} Measurements near the noise level carry little information about the source, so a quantity enters the loss only where the relevant filters reach S/N $\geq 5$ in PSF flux, or S/N $\geq 3$ for magnitudes. The quantities have different units and heavy tails, so we map each to a standard normal distribution through 1024 empirical quantiles of the training stamps and clip it at $\pm4$. Every target then contributes on the same scale, and outliers cannot dominate the squared error.

\paragraph{Head inputs.} The head reads $[F;T]$, the feature map concatenated with the band tokens of all filters (768 channels for Rubin), so that it can use the information of each filter separately. It averages these features at up to 32 pixels sampled from the target segment, which separates the source from its neighbors, and over disks of radius 3, 6, and 12 pixels around the centroid of those pixels. At the Rubin pixel scale of $0.2''$, these radii match the $0.6''$, $1.2''$, and $2.5''$ apertures that define the concentration indices. Catalog measurements also depend on depth, so the head receives the logarithm of the noise level of every filter available in the stamp, standardized over the training set, and zero for unavailable filters. The segment is used only if it belongs to the target: we discard it if its flux-weighted centroid lies more than 5 pixels from the stamp center, or if its flux exceeds three times the catalog flux of the source in the reference filter, which indicates a neighbor merged into the segment. Stamps whose segment covers fewer than 8 pixels of the view do not enter $\mathcal{L}_{\mathrm{cat}}$.

\paragraph{Astreon-Roman.}
The Roman dataset provides no catalog of this kind, so we measure the targets from the stamps (\cref{sec:preprocessing}). For each of the eight filters, they are the magnitude within a radius of $0.4''$, two concentration indices (the ratio of the fluxes within 3 and 6 pixels, and within 6 and 12 pixels), the ratio of the flux within 20 pixels to the $0.4''$ aperture flux, the second-moment size, and the blendedness, defined as the share of the 12-pixel aperture flux that belongs to neighbors. We add the colors of 12 filter pairs that were observed together and the footprint area of the target segment. These are 61 targets. The sizes are not corrected for the PSF, and the S\'ersic index and the bulge and disk radii are left out because they require a PSF model. Selection and scaling follow the Rubin targets, with the $0.4''$ aperture flux in place of the PSF flux. Because of the additional filters, the catalog head of Astreon-Roman has 0.36M parameters instead of 0.21M.

\section{Pretraining settings}
\label{app:hparams}

Table~\ref{tab:hparams} lists the settings of both models. We tuned the learning rate, the SIGReg weight, and the weight decay for Astreon-Rubin on 5{,}000 stamps at a batch size of 128 and scaled them to a batch size of 512. Astreon-Roman uses the same values without further tuning. The learning rate follows the square-root rule for Adam. The Epps--Pulley statistic grows in proportion to the number of samples, so we keep $\lambda$ times the batch size fixed, which preserves the balance between the invariance term and SIGReg found in tuning. A weight decay of 0.05 gives AdamW a timescale $1/(\eta\,\mathrm{wd})$ of 20{,}000 steps, about a fifth of each run.

\begin{table}[h]
  \caption{Pretraining settings. Values that span both columns are shared. Of the 1,495,168 Roman stamps in \cref{tab:roman}, nine have no available filter and are not used.}
  \label{tab:hparams}
  \centering
  \small
  \begin{tabular}{@{}lcc@{}}
    \toprule
    Setting & Astreon-Rubin & Astreon-Roman \\
    \midrule
    Training stamps & 1,646,048 & 1,495,159 \\
    Training fields & 5 & 4 \\
    Filters & 6 & 8 \\
    Catalog targets & 55 & 61 \\
    Steps (30 epochs) & 96,420 & 87,600 \\
    Hardware & \multicolumn{2}{c}{1 NVIDIA H200 NVL} \\
    Wall-clock time & 20.9 h & 18.8 h \\
    Peak GPU memory & 83.8 GB & 84.4 GB \\
    \midrule
    Batch size & \multicolumn{2}{c}{512} \\
    Views & \multicolumn{2}{c}{2 global ($112^2$ px), 2 local ($56^2$ px)} \\
    Optimizer & \multicolumn{2}{c}{AdamW, $\beta=(0.9, 0.999)$} \\
    Peak learning rate & \multicolumn{2}{c}{$10^{-3}$} \\
    Schedule & \multicolumn{2}{c}{2 warm-up epochs, cosine to 10\% of peak} \\
    Weight decay & \multicolumn{2}{c}{0.05, not on biases or norms} \\
    Gradient clipping & \multicolumn{2}{c}{1.0} \\
    SIGReg weight $\lambda$ & \multicolumn{2}{c}{0.005} \\
    SIGReg directions $S$ & \multicolumn{2}{c}{1024} \\
    Pooling width $\sigma$ & \multicolumn{2}{c}{16 px} \\
    Catalog weight $w_{\mathrm{cat}}$ & \multicolumn{2}{c}{0.25} \\
    Stochastic depth & \multicolumn{2}{c}{0 to 0.05} \\
    Precision & \multicolumn{2}{c}{bfloat16 mixed} \\
    \bottomrule
  \end{tabular}
\end{table}

\section{Downstream evaluation details}
\label{app:downstream}

\paragraph{Encoders and inputs.}
\Cref{tab:inputs} lists what each model receives and which output we use. For Astreon, the noise level $\sigma_b$ of filter $b$ is the median over the training images of a robust spread, 1.4826 times the median absolute deviation, of the pixels in a 16-pixel frame along the image border. Galaxies in Galaxy Zoo 3D fill the frame, so there we use the differences between neighboring pixels, divided by $\sqrt{2}$. We describe the Legacy Survey filters to Astreon by the wavelengths 480.8, 641.8, 781.5, and 916.9\,nm for $g$, $r$, $i$, and $z$. The filter embedding $e_b$ is interpolated linearly in log wavelength between the two nearest pretraining filters. The $g$ band lies blueward of all Roman filters, so Astreon-Roman uses the embedding of F062 for it. AION-1 receives the images in its input slots for DES $g$, $r$, $i$, and $z$. Filters that are missing are marked as unavailable for Astreon and left out for AION-1.

\begin{table}[h]
\centering
\caption{Inputs and outputs of the models. $I$ is the calibrated flux and $\sigma_b$ the noise level of filter $b$. Weights are in millions. $^\dagger$Trained from scratch.}
\label{tab:inputs}
\footnotesize
\begin{tabular}{@{}lrlll@{}}
\toprule
Model & Weights & Filters & Input & Output used \\
\midrule
Astreon-Rubin, -Roman & 15.8 & $griz$ & $\operatorname{arcsinh}(I / \sigma_b)$, 96 px & feature map, Gaussian \\
AION-1 Base & 129.7 & $griz$ & calibrated flux through its image tokenizer, 96 px & feature map, Gaussian \\
AstroCLIP & 315.5 & $grz$ & Legacy Survey color image, zero-padded to 144 px & image embedding \\
DINOv2 ViT-g/14 & 1{,}134.8 & $grz$ & $\operatorname{arcsinh}(I / \sigma_b)$ of $z, r, g$ as RGB, resized to 224 px & feature map, Gaussian \\
ZooBot ConvNeXt-Nano & 15.0 & $grz$ & Legacy Survey color image, resized to 224 px & pooled features \\
EfficientNet-B3$^\dagger$ & 10.7 & $griz$ & $\operatorname{arcsinh}(I / \sigma_b) / 3$, resized to 224 px & class scores \\
ConvNeXt-Tiny$^\dagger$ & 27.8 & $griz$ & $\operatorname{arcsinh}(I / \sigma_b) / 3$, 96 px & five properties \\
Residual U-Net$^\dagger$ & 7.2 & $griz$ & $\operatorname{arcsinh}(I / \sigma_b) / 3$, 96 px & two masks \\
\bottomrule
\end{tabular}
\end{table}

\paragraph{Splits and exclusions.}
Galaxy10 has no validation split, so we hold out a stratified tenth of its training galaxies. We remove objects within $40''$ of a source in either pretraining dataset, objects without a usable filter, and galaxies that also appear in the test or validation split. This removes 5 of 6,408 training galaxies in Galaxy10, and 770 training, 94 validation, and 97 test galaxies in PROVABGS. It removes none in Galaxy Zoo 3D. In PROVABGS, 4,351 test galaxies lie within $36''$ of a training or validation galaxy, so their cutouts may overlap. Without them, the mean $R^2$ of the models rises by between 0.001 and 0.024 (measured with the spatial mean for Astreon and AION-1 and the summary token for DINOv2), so this overlap does not inflate the scores. We cannot check which of the test galaxies the other encoders saw during their own pretraining.

\paragraph{Probes.}
Features are standardized with the mean and standard deviation of the training set. The logistic regression is multinomial with an L2 penalty, and its inverse strength $C$ is chosen from 0.001, 0.01, 0.1, and 1. The MLP has one hidden layer of 256 units with GELU and dropout of 0.1. We train it with AdamW, a batch size of 256, and a weight decay of 0.01 for up to 50 epochs, stop after 5 epochs without improvement, and choose the learning rate from $3 \times 10^{-4}$ and $10^{-3}$. PROVABGS targets are standardized, and one MLP predicts all five. In the label efficiency experiment, the MLP takes as many steps per epoch as with the full training set.

\paragraph{Segmentation.}
The decoder follows the upscaling part of the mask decoder of Segment Anything \citep{kirillov2023sam}: two transposed convolutions with 64 and 32 channels, followed by a $1 \times 1$ convolution to the two masks. It is trained on the maps of volunteer votes, scaled to a maximum of 1, with a mean squared error, AdamW, and a batch size of 32 for up to 100 epochs. A tenth of the training galaxies decides when to stop. For scoring, a pixel belongs to a structure if at least one of the up to 15 volunteers marked it, and the threshold on the predicted map is chosen per structure on the 142 separate galaxies.

\paragraph{Networks trained from scratch.}
All three networks receive $griz$ images scaled as for Astreon and divided by 3. They are trained with AdamW, a weight decay of 0.05, gradient clipping at 1, and a cosine schedule (after a warm-up of 5 epochs for EfficientNet-B3 and 2 for ConvNeXt-Tiny), and we keep the best epoch on validation data. EfficientNet-B3 is trained for 100 epochs on images resized to 224 pixels with random rotations, reflections, and shifts of up to 10\%. ConvNeXt-Tiny is trained for 40 epochs and the U-Net for 100 epochs at 96 pixels with random reflections and rotations by multiples of $90^\circ$. The learning rate is chosen from the same two values as for the MLP, with the first seed.

\paragraph{Uncertainty.}
We group the test objects into HEALPix cells \citep{gorski2005healpix} with $N_{\mathrm{side}} = 64$, which are about $0.9^\circ$ wide, and draw cells with replacement. For models with several seeds, the score of each resample is averaged over the seeds.

\paragraph{Direct cross-survey transfer.}
Of 2,000 galaxy pairs, 1,556 passed the $r$-band registration
criteria, which favor well-resolved galaxies with high
contrast. We resampled PS1 images onto the DECaLS grid and
used the central $96\times96$ pixels with Gaussian pooling
($\sigma=16$ pixels). For Astreon, we estimated the sky and
noise separately for each image and filter using the outer
12-pixel border.

We assigned galaxies to folds using $1^\circ$ cells in right
ascension and declination. We selected the regularization
parameter $C\in\{0.001,0.01,0.1,1\}$ using four inner sky
folds. We computed paired 95\% intervals from 5,000 bootstrap
resamples of sky cells within each test fold.

For smooth versus featured galaxies and bar detection,
respectively, the AUROC differences between Astreon-Rubin
and AION-1 Base were $+0.013$ $[-0.005,0.032]$ and
$-0.017$ $[-0.053,0.019]$ on PS1 $grz$. On PS1 $grizy$,
the corresponding differences were $+0.121$ $[0.094,0.150]$
and $+0.004$ $[-0.038,0.047]$.

Mapping the same PS1 $grz$ images to the HSC channels of
AION-1 Base instead of the DES channels reduced AUROC from
0.945 to 0.856 for smooth versus featured galaxies and from
0.790 to 0.580 for bar detection. The mapping changes both
the flux scaling and the modality embedding.

\section{Additional downstream results}
\label{app:results}

\Cref{tab:galaxy10,tab:provabgs,tab:gz3d} give the scores of all models with their intervals, and \cref{tab:differences} gives the paired differences between Astreon and AION-1 Base. Unless stated otherwise, encoders with a feature map use Gaussian pooling.

\begin{table}[h]
\centering
\caption{Galaxy10 in percent, with 95\% intervals. $^\dagger$Trained from scratch.}
\label{tab:galaxy10}
\footnotesize
\begin{tabular}{@{}lcccc@{}}
\toprule
Model & Accuracy, linear & Accuracy, MLP & Macro-F1, linear & Macro-F1, MLP \\
\midrule
Astreon-Rubin & 78.3 {\scriptsize [75.3, 81.2]} & 75.9 {\scriptsize [73.2, 78.7]} & 75.4 {\scriptsize [70.6, 79.1]} & 73.1 {\scriptsize [68.7, 76.5]} \\
Astreon-Roman & 76.0 {\scriptsize [73.0, 79.0]} & 69.8 {\scriptsize [66.8, 72.8]} & 72.9 {\scriptsize [68.4, 76.7]} & 65.7 {\scriptsize [61.1, 69.4]} \\
AION-1 Base & 83.2 {\scriptsize [80.5, 85.8]} & 81.5 {\scriptsize [78.9, 84.1]} & 80.5 {\scriptsize [76.1, 84.0]} & 79.5 {\scriptsize [75.9, 82.4]} \\
DINOv2 & 82.3 {\scriptsize [79.7, 84.9]} & 81.8 {\scriptsize [79.4, 84.2]} & 79.9 {\scriptsize [75.6, 83.3]} & 78.8 {\scriptsize [74.6, 81.8]} \\
ZooBot & 89.8 {\scriptsize [87.7, 91.9]} & 89.2 {\scriptsize [87.2, 91.0]} & 86.8 {\scriptsize [82.6, 89.9]} & 86.0 {\scriptsize [81.9, 88.9]} \\
EfficientNet-B3$^\dagger$ & -- & 86.4 {\scriptsize [84.4, 88.4]} & -- & 84.4 {\scriptsize [81.2, 86.7]} \\
\bottomrule
\end{tabular}
\end{table}

\begin{table}[h]
\centering
\caption{PROVABGS: $R^2$ of each property from the image alone, with 95\% intervals. $^\dagger$Trained from scratch.}
\label{tab:provabgs}
\footnotesize
\begin{tabular}{@{}lcccccc@{}}
\toprule
Model & Mean & Redshift & Stellar mass & Age & Metallicity & Specific SFR \\
\midrule
Astreon-Rubin & 0.543 & 0.779 & 0.744 & 0.269 & 0.369 & 0.554 \\[-2pt]
 & {\scriptsize [0.535, 0.551]} & {\scriptsize [0.769, 0.788]} & {\scriptsize [0.732, 0.756]} & {\scriptsize [0.249, 0.289]} & {\scriptsize [0.351, 0.386]} & {\scriptsize [0.539, 0.570]} \\
Astreon-Roman & 0.513 & 0.747 & 0.693 & 0.241 & 0.358 & 0.528 \\[-2pt]
 & {\scriptsize [0.505, 0.521]} & {\scriptsize [0.736, 0.757]} & {\scriptsize [0.679, 0.707]} & {\scriptsize [0.225, 0.257]} & {\scriptsize [0.342, 0.374]} & {\scriptsize [0.513, 0.543]} \\
AION-1 Base & 0.567 & 0.798 & 0.776 & 0.290 & 0.394 & 0.580 \\[-2pt]
 & {\scriptsize [0.559, 0.575]} & {\scriptsize [0.789, 0.806]} & {\scriptsize [0.764, 0.786]} & {\scriptsize [0.269, 0.310]} & {\scriptsize [0.376, 0.410]} & {\scriptsize [0.565, 0.594]} \\
AstroCLIP & 0.570 & 0.812 & 0.758 & 0.311 & 0.388 & 0.578 \\[-2pt]
 & {\scriptsize [0.561, 0.578]} & {\scriptsize [0.804, 0.820]} & {\scriptsize [0.747, 0.770]} & {\scriptsize [0.290, 0.332]} & {\scriptsize [0.371, 0.405]} & {\scriptsize [0.563, 0.593]} \\
DINOv2 & 0.506 & 0.749 & 0.695 & 0.235 & 0.348 & 0.500 \\[-2pt]
 & {\scriptsize [0.498, 0.513]} & {\scriptsize [0.739, 0.759]} & {\scriptsize [0.684, 0.706]} & {\scriptsize [0.216, 0.253]} & {\scriptsize [0.330, 0.366]} & {\scriptsize [0.486, 0.514]} \\
ConvNeXt-Tiny$^\dagger$ & 0.633 & 0.864 & 0.837 & 0.374 & 0.469 & 0.620 \\[-2pt]
 & {\scriptsize [0.625, 0.640]} & {\scriptsize [0.857, 0.871]} & {\scriptsize [0.828, 0.845]} & {\scriptsize [0.352, 0.396]} & {\scriptsize [0.452, 0.486]} & {\scriptsize [0.605, 0.635]} \\
\bottomrule
\end{tabular}
\end{table}

\begin{table}[h]
\centering
\caption{Galaxy Zoo 3D, with 95\% intervals: IoU averaged over the 473 test galaxies with spiral arms and the 349 with a bar. $^\dagger$Trained from scratch.}
\label{tab:gz3d}
\footnotesize
\begin{tabular}{@{}lcc@{}}
\toprule
Model & Spiral arms & Bars \\
\midrule
Astreon-Rubin & 0.696 {\scriptsize [0.682, 0.710]} & 0.506 {\scriptsize [0.487, 0.524]} \\
Astreon-Roman & 0.694 {\scriptsize [0.680, 0.708]} & 0.509 {\scriptsize [0.491, 0.528]} \\
AION-1 Base & 0.693 {\scriptsize [0.678, 0.707]} & 0.506 {\scriptsize [0.487, 0.524]} \\
Residual U-Net$^\dagger$ & 0.694 {\scriptsize [0.679, 0.709]} & 0.525 {\scriptsize [0.504, 0.544]} \\
\bottomrule
\end{tabular}
\end{table}

\begin{table}[h]
\centering
\caption{Paired differences with 95\% intervals.}
\label{tab:differences}
\footnotesize
\begin{tabular}{@{}lccc@{}}
\toprule
Metric & Rubin $-$ AION-1 & Roman $-$ AION-1 & Rubin $-$ Roman \\
\midrule
Galaxy10 accuracy, linear (points) & $-$4.9 {\scriptsize [$-$7.9, $-$2.0]} & $-$7.2 {\scriptsize [$-$10.1, $-$4.3]} & $+$2.3 {\scriptsize [$-$0.5, $+$5.0]} \\
Galaxy10 accuracy, MLP (points) & $-$5.6 {\scriptsize [$-$8.0, $-$3.2]} & $-$11.8 {\scriptsize [$-$14.6, $-$9.1]} & $+$6.2 {\scriptsize [$+$3.6, $+$8.7]} \\
Galaxy10 macro-F1, linear (points) & $-$5.1 {\scriptsize [$-$9.3, $-$1.3]} & $-$7.6 {\scriptsize [$-$11.1, $-$4.1]} & $+$2.4 {\scriptsize [$-$1.2, $+$6.0]} \\
Galaxy10 macro-F1, MLP (points) & $-$6.4 {\scriptsize [$-$9.6, $-$3.4]} & $-$13.8 {\scriptsize [$-$17.5, $-$10.5]} & $+$7.4 {\scriptsize [$+$4.4, $+$10.7]} \\
PROVABGS, mean $R^2$ & $-$0.024 {\scriptsize [$-$0.030, $-$0.019]} & $-$0.054 {\scriptsize [$-$0.060, $-$0.049]} & $+$0.030 {\scriptsize [$+$0.025, $+$0.034]} \\
PROVABGS, redshift $R^2$ & $-$0.019 {\scriptsize [$-$0.025, $-$0.013]} & $-$0.051 {\scriptsize [$-$0.058, $-$0.044]} & $+$0.032 {\scriptsize [$+$0.026, $+$0.038]} \\
PROVABGS, stellar mass $R^2$ & $-$0.031 {\scriptsize [$-$0.038, $-$0.024]} & $-$0.082 {\scriptsize [$-$0.091, $-$0.073]} & $+$0.051 {\scriptsize [$+$0.043, $+$0.059]} \\
PROVABGS, age $R^2$ & $-$0.021 {\scriptsize [$-$0.033, $-$0.009]} & $-$0.049 {\scriptsize [$-$0.061, $-$0.037]} & $+$0.028 {\scriptsize [$+$0.018, $+$0.038]} \\
PROVABGS, metallicity $R^2$ & $-$0.025 {\scriptsize [$-$0.033, $-$0.017]} & $-$0.036 {\scriptsize [$-$0.045, $-$0.027]} & $+$0.011 {\scriptsize [$+$0.003, $+$0.019]} \\
PROVABGS, specific SFR $R^2$ & $-$0.026 {\scriptsize [$-$0.033, $-$0.018]} & $-$0.052 {\scriptsize [$-$0.059, $-$0.044]} & $+$0.026 {\scriptsize [$+$0.020, $+$0.032]} \\
Galaxy Zoo 3D, spiral arm IoU & $+$0.004 {\scriptsize [$+$0.000, $+$0.007]} & $+$0.002 {\scriptsize [$-$0.002, $+$0.005]} & $+$0.002 {\scriptsize [$-$0.002, $+$0.006]} \\
Galaxy Zoo 3D, bar IoU & 0.000 {\scriptsize [$-$0.010, $+$0.010]} & $+$0.004 {\scriptsize [$-$0.005, $+$0.012]} & $-$0.004 {\scriptsize [$-$0.012, $+$0.004]} \\
\bottomrule
\end{tabular}
\end{table}

\paragraph{Pooling.}
\Cref{tab:pooling} compares the readouts. We chose the Gaussian window for all encoders with a feature map because it matched or exceeded the spatial mean on the validation data of Galaxy10 and PROVABGS. For DINOv2, it also exceeded the summary token, which scores 80.2\% and 78.4\% on Galaxy10 with the linear and the MLP probe and 0.467 on PROVABGS. Adding the pooled band tokens $T$ to the Astreon features raises the mean $R^2$ on PROVABGS by 0.009 for Rubin and 0.020 for Roman. We do not use this in the main comparison.

\begin{table}[h]
\centering
\caption{Readouts of the encoders with a feature map: Gaussian window, spatial mean, and Gaussian window on the features and the band tokens $T$ of Astreon. Accuracy is in percent. Readouts were chosen on validation scores.}
\label{tab:pooling}
\footnotesize
\begin{tabular}{@{}llcccccc@{}}
\toprule
 & & \multicolumn{3}{c}{Validation} & \multicolumn{3}{c}{Test} \\
\cmidrule(lr){3-5}\cmidrule(l){6-8}
Metric & Model & Gaussian & Mean & Gaussian, $[F; T]$ & Gaussian & Mean & Gaussian, $[F; T]$ \\
\midrule
Galaxy10 accuracy, linear & Astreon-Rubin & 76.0 & 66.4 & 74.7 & 78.3 & 68.5 & 77.5 \\
 & Astreon-Roman & 75.6 & 63.9 & 72.8 & 76.0 & 66.8 & 73.4 \\
 & AION-1 Base & 82.0 & 81.3 & -- & 83.2 & 83.5 & -- \\
 & DINOv2 & 81.2 & 79.8 & -- & 82.3 & 79.9 & -- \\
\midrule
Galaxy10 accuracy, MLP & Astreon-Rubin & 74.1 & 62.7 & 72.9 & 75.9 & 66.4 & 75.3 \\
 & Astreon-Roman & 69.7 & 59.0 & 70.3 & 69.8 & 61.9 & 71.0 \\
 & AION-1 Base & 82.0 & 81.5 & -- & 81.5 & 81.5 & -- \\
 & DINOv2 & 81.5 & 78.6 & -- & 81.8 & 78.1 & -- \\
\midrule
PROVABGS mean $R^2$ & Astreon-Rubin & 0.551 & 0.449 & 0.559 & 0.543 & 0.439 & 0.552 \\
 & Astreon-Roman & 0.517 & 0.444 & 0.538 & 0.513 & 0.441 & 0.533 \\
 & AION-1 Base & 0.576 & 0.576 & -- & 0.567 & 0.567 & -- \\
 & DINOv2 & 0.507 & 0.453 & -- & 0.506 & 0.451 & -- \\
\bottomrule
\end{tabular}
\end{table}

\paragraph{Missing filters.}
\Cref{tab:filters} lists the accuracies behind \cref{fig:robustness}a and b, together with the separate probes and the joint probe that never sees $r$ alone. Probes that are applied to a filter set they have not seen depend strongly on $C$. \Cref{tab:strengths} therefore gives their accuracy for every value.

\begin{table}[h]
\centering
\caption{Missing filters on Galaxy10: accuracy of the linear probe in percent, with 95\% intervals, for each filter set given to the encoder.}
\label{tab:filters}
\footnotesize
\begin{tabular}{@{}llcccc@{}}
\toprule
Probe & Model & $griz$ & $grz$ & $gr$ & $r$ \\
\midrule
Fixed & Astreon-Rubin & 78.3 {\scriptsize [75.3, 81.2]} & 70.4 {\scriptsize [67.1, 73.5]} & 44.2 {\scriptsize [40.8, 47.7]} & 37.6 {\scriptsize [34.2, 41.0]} \\
 & Astreon-Roman & 76.0 {\scriptsize [73.0, 79.0]} & 66.0 {\scriptsize [62.7, 69.2]} & 53.1 {\scriptsize [49.7, 56.5]} & 46.0 {\scriptsize [42.6, 49.3]} \\
 & AION-1 Base & 83.2 {\scriptsize [80.5, 85.8]} & 25.4 {\scriptsize [22.4, 28.5]} & 13.8 {\scriptsize [11.5, 16.3]} & 14.7 {\scriptsize [12.3, 17.1]} \\
\midrule
Joint & Astreon-Rubin & 77.6 {\scriptsize [74.6, 80.6]} & 77.3 {\scriptsize [74.4, 80.2]} & 75.6 {\scriptsize [72.7, 78.6]} & 74.1 {\scriptsize [71.1, 77.1]} \\
 & Astreon-Roman & 74.5 {\scriptsize [71.5, 77.5]} & 73.9 {\scriptsize [70.8, 76.8]} & 74.0 {\scriptsize [70.9, 77.0]} & 74.6 {\scriptsize [71.5, 77.7]} \\
 & AION-1 Base & 80.3 {\scriptsize [77.5, 83.1]} & 73.6 {\scriptsize [70.5, 76.7]} & 70.4 {\scriptsize [67.2, 73.5]} & 61.4 {\scriptsize [58.1, 64.7]} \\
\midrule
Joint without $r$ alone & Astreon-Rubin & 79.0 {\scriptsize [76.0, 81.9]} & 77.6 {\scriptsize [74.7, 80.5]} & 76.3 {\scriptsize [73.3, 79.1]} & 54.5 {\scriptsize [51.0, 57.9]} \\
 & Astreon-Roman & 73.5 {\scriptsize [70.5, 76.6]} & 74.6 {\scriptsize [71.6, 77.5]} & 73.6 {\scriptsize [70.5, 76.6]} & 66.5 {\scriptsize [63.1, 69.7]} \\
 & AION-1 Base & 81.4 {\scriptsize [78.7, 84.2]} & 73.2 {\scriptsize [70.2, 76.4]} & 71.0 {\scriptsize [67.8, 74.0]} & 22.4 {\scriptsize [19.4, 25.3]} \\
\midrule
Separate & Astreon-Rubin & 78.3 {\scriptsize [75.3, 81.2]} & 78.0 {\scriptsize [75.0, 80.9]} & 77.3 {\scriptsize [74.4, 80.2]} & 75.6 {\scriptsize [72.7, 78.5]} \\
 & Astreon-Roman & 76.0 {\scriptsize [73.0, 79.0]} & 74.9 {\scriptsize [71.9, 77.8]} & 75.0 {\scriptsize [72.1, 78.0]} & 74.7 {\scriptsize [71.7, 77.8]} \\
 & AION-1 Base & 83.2 {\scriptsize [80.5, 85.8]} & 74.6 {\scriptsize [71.6, 77.7]} & 72.7 {\scriptsize [69.6, 75.8]} & 64.9 {\scriptsize [61.8, 68.2]} \\
\bottomrule
\end{tabular}
\end{table}

\begin{table}[h]
\centering
\caption{Accuracy in percent on $griz$ $\rightarrow$ on $r$ alone, for each inverse regularization strength $C$ of the linear probe. An asterisk marks the value chosen on validation data with the filter sets that the probe was trained on.}
\label{tab:strengths}
\footnotesize
\begin{tabular}{@{}llcccc@{}}
\toprule
Probe & Model & $C = 0.001$ & $C = 0.01$ & $C = 0.1$ & $C = 1$ \\
\midrule
Fixed & Astreon-Rubin & 64.3 $\rightarrow$ 58.9 & 72.4 $\rightarrow$ 59.3 & 77.3 $\rightarrow$ 49.2 & 78.3 $\rightarrow$ 37.6* \\
 & Astreon-Roman & 59.7 $\rightarrow$ 50.1 & 66.7 $\rightarrow$ 50.9 & 73.5 $\rightarrow$ 49.5 & 76.0 $\rightarrow$ 46.0* \\
 & AION-1 Base & 79.0 $\rightarrow$ 21.9 & 82.7 $\rightarrow$ 11.2 & 83.2 $\rightarrow$ 14.7* & 82.2 $\rightarrow$ 20.0 \\
\midrule
Joint without $r$ alone & Astreon-Rubin & 64.8 $\rightarrow$ 60.4 & 71.7 $\rightarrow$ 64.4 & 76.9 $\rightarrow$ 65.1 & 79.0 $\rightarrow$ 54.5* \\
 & Astreon-Roman & 58.8 $\rightarrow$ 54.0 & 66.3 $\rightarrow$ 62.6 & 71.9 $\rightarrow$ 65.7 & 73.5 $\rightarrow$ 66.5* \\
 & AION-1 Base & 77.0 $\rightarrow$ 15.5 & 80.9 $\rightarrow$ 10.6 & 81.8 $\rightarrow$ 18.2 & 81.4 $\rightarrow$ 22.4* \\
\bottomrule
\end{tabular}
\end{table}

\paragraph{Label efficiency.}
\Cref{tab:labels} lists the accuracies behind \cref{fig:robustness}c and those of the MLP probe.

\begin{table}[h]
\centering
\caption{Label efficiency on Galaxy10: accuracy in percent for each number of training galaxies, as mean $\pm$ standard deviation over ten draws.}
\label{tab:labels}
\footnotesize
\begin{tabular}{@{}llcccccc@{}}
\toprule
Probe & Model & 64 & 319 & 640 & 1{,}599 & 3{,}200 & 6{,}403 \\
\midrule
Linear & Astreon-Rubin & 48.2 $\pm$ 2.0 & 62.3 $\pm$ 1.5 & 66.8 $\pm$ 1.6 & 72.2 $\pm$ 1.0 & 76.0 $\pm$ 0.8 & 78.3 \\
 & Astreon-Roman & 41.0 $\pm$ 1.6 & 56.3 $\pm$ 2.3 & 61.1 $\pm$ 1.4 & 68.1 $\pm$ 1.0 & 72.4 $\pm$ 0.9 & 76.0 \\
 & AION-1 Base & 57.6 $\pm$ 2.6 & 71.4 $\pm$ 1.9 & 75.4 $\pm$ 2.0 & 79.2 $\pm$ 0.5 & 81.2 $\pm$ 0.6 & 83.2 \\
\midrule
MLP & Astreon-Rubin & 46.6 $\pm$ 2.0 & 62.3 $\pm$ 1.8 & 66.7 $\pm$ 1.4 & 71.6 $\pm$ 0.7 & 74.7 $\pm$ 0.8 & 75.9 \\
 & Astreon-Roman & 38.4 $\pm$ 1.4 & 53.9 $\pm$ 1.8 & 59.8 $\pm$ 1.1 & 65.5 $\pm$ 1.1 & 69.5 $\pm$ 0.9 & 69.8 \\
 & AION-1 Base & 56.3 $\pm$ 2.4 & 70.3 $\pm$ 1.6 & 74.5 $\pm$ 1.9 & 78.3 $\pm$ 0.6 & 80.5 $\pm$ 0.6 & 81.5 \\
\bottomrule
\end{tabular}
\end{table}

\ifshowpending
\paragraph{Strong lens finding.}
% PENDING (lens finding): intervals, paired differences, and the image scaling test.
\pendingbox{4.5cm}{Additional lens finding results}
\fi

\end{document}